%% file: main.tex
\RequirePackage[T1]{fontenc}
\documentclass[letterpaper,journal]{IEEEtran}
\usepackage{cite}
\usepackage{amsmath,amssymb}
\usepackage{graphicx}
\usepackage{color}
\usepackage{stfloats}
\usepackage[below]{placeins}
\usepackage{url}
\usepackage[hidelinks]{hyperref}
\hypersetup{pdfauthor={Jinming Zhang, Wei Rao, Eng Siong Chng, Haizhou Li}}

\def\IEEEbibitemsep{0pt plus 0.3pt}

\begin{document}
\title{StreamFlowTSE: Flow-Based Streaming Target Speaker Extraction with Role-Aware History Conditioning}
\author{Jinming Zhang, Wei Rao, Eng Siong Chng, and Haizhou Li%
\thanks{Jinming Zhang and Haizhou Li are with The Chinese University of Hong Kong, Shenzhen, China, and Shenzhen Loop Area Institute, China (e-mail: pmhuan1212@gmail.com; haizhouli@cuhk.edu.cn).}%
\thanks{Wei Rao and Eng Siong Chng are with Nanyang Technological University, Singapore (e-mail: wei.rao@ntu.edu.sg; aseschng@ntu.edu.sg).}}
\maketitle

\input{sections/00_abstract}


\input{sections/01_introduction}
\input{sections/02_related_work}
\input{sections/03_method}
\input{sections/04_training}
\input{sections/05_experiments}
\input{sections/06_results}

\input{sections/ablation_studies}
\input{sections/07_conclusion}
\FloatBarrier

\IEEEtriggeratref{48}
\bibliographystyle{IEEEtran}
\bibliography{references}
\end{document}


\title{Supplementary Material for StreamFlowTSE: Flow-Based Streaming Target Speaker Extraction with Role-Aware History Conditioning}
\author{}
\maketitle

\renewcommand{\thesection}{S-\Roman{section}}
\renewcommand{\thetable}{S-\Roman{table}}
\renewcommand{\thefigure}{S-\arabic{figure}}

\noindent This supplementary material provides additional baseline analyses, ablation studies, complexity measurements, and diagnostics supporting the main manuscript. Specifically, Sections~\ref{sec:supp_meanflow}--\ref{sec:supp_lauratse_vctk} cover baseline protocols and checkpoint analyses (MeanFlowTSE offline and chunk-retrained variants, codec-LM SI-SDR, and LauraTSE VCTK2Mix checkpoints); Sections~\ref{sec:supp_nfe}--\ref{sec:supp_role_diag} present StreamFlowTSE step-count trade-offs, Stage~2 leave-one-out loss ablations, model complexity, and role-adaptation diagnostics; and Section~\ref{sec:supp_startse} compares StreamFlowTSE against published StarTSE results and our evaluation of LTR. Unless noted otherwise, evaluations follow the test splits and metrics in Section~V of the main paper.

\section{MeanFlowTSE Offline and Chunk-Retrained Protocols}
\label{sec:supp_meanflow}

The released evaluation pipeline of MeanFlowTSE~\cite{shimizu2025meanflowtse} is not strictly full-utterance offline: while its mixture-ratio (MR) predictor runs offline over the full utterance, its flow separator processes the utterance in 3-s chunks matching the training crop length. Table~\ref{tab:meanflow_protocols} therefore compares this released protocol against a fully offline variant using the identical clean and noisy checkpoints:
\begin{itemize}
    \item \textbf{Official (3-s separator):} The MR predictor runs once over the full utterance, whereas the separator partitions the utterance spectrum into 3-s chunks sharing that utterance-level MR estimate and enrollment, concatenating the outputs before inverse STFT.
    \item \textbf{Fully offline (full-utterance):} Both the MR predictor and the separator process the full utterance in a single forward pass.
\end{itemize}

Although the official protocol segments separator inference into 3-s chunks rather than running fully offline, it outperforms the fully offline variant on every clean metric (gaining $+0.94$~dB SI-SDR, cutting WER by 1.84 percentage points, and reducing SCR by more than half) and achieves stronger non-intrusive quality, lower WER, and lower SCR on noisy mixtures (with the fully offline variant edging it out slightly in noisy PESQ). Because the official protocol achieves stronger overall performance, we report it as the offline reference in Tables~I--III of the main paper.

\begin{table}[!t]
\centering
\caption{Official 3-s separator vs.\ fully offline MeanFlowTSE inference protocols on Libri2Mix.}
\label{tab:meanflow_protocols}
\footnotesize
\renewcommand{\arraystretch}{0.98}
\setlength{\tabcolsep}{2.5pt}
\begin{tabular*}{\columnwidth}{@{\extracolsep{\fill}}lcccc@{}}
\hline
& \multicolumn{2}{c}{Noisy} & \multicolumn{2}{c}{Clean} \\
\cline{2-3}\cline{4-5}
Metric & Official (3~s) & Full offline & Official (3~s) & Full offline \\
\hline
PESQ $\uparrow$               & 2.21 & \textbf{2.28} & \textbf{3.22} & 3.17 \\
ESTOI $\uparrow$              & \textbf{0.82} & \textbf{0.82} & \textbf{0.92} & 0.91 \\
SI-SDR $\uparrow$             & \textbf{12.68} & 12.67 & \textbf{18.64} & 17.70 \\
DNSMOS $\uparrow$             & \textbf{3.15} & 3.10 & \textbf{3.20} & 3.14 \\
P.808 MOS $\uparrow$          & \textbf{3.55} & 3.53 & \textbf{3.68} & 3.66 \\
WER (\%) $\downarrow$         & \textbf{6.75} & 7.00 & \textbf{3.24} & 5.08 \\
WavLM SIM $\uparrow$          & \textbf{0.97} & \textbf{0.97} & \textbf{0.99} & 0.98 \\
SCR (\%) $\downarrow$   & \textbf{1.30} & 1.77 & \textbf{0.98} & 2.20 \\
\hline
\end{tabular*}
\end{table}

Table~\ref{tab:meanflow_retrained} reports an alternative \textbf{chunk-retrained} streaming adaptation of MeanFlowTSE evaluated on Libri2Mix and VCTK2Mix. Following the same separate clean and noisy Libri2Mix training setups as the original MeanFlowTSE and our main experiments, we change only the chunk size and retrain both the separator and the mixture-ratio predictor from scratch (evaluating the noisy models zero-shot on VCTK2Mix). Compared with the causal 3-s sliding-window baseline in Tables~I--III of the main paper, chunk retraining avoids re-evaluating a 3-s window every hop---reducing compute and slightly lowering RTF---and achieves higher SI-SDR at longer chunks (512--1,024~ms) on noisy Libri2Mix and VCTK2Mix. However, without causal history, speaker confusion increases at 512~ms (1.40\%/3.52\% vs.\ 1.08\%/2.40\% clean/noisy SCR) and quality degrades sharply at shorter chunks (128--256~ms). Across every benchmark, condition, and chunk size, StreamFlowTSE substantially outperforms both streaming adaptations of MeanFlowTSE in SI-SDR.

\begin{table*}[!t]
\centering
\caption{Chunk-retrained streaming MeanFlowTSE on Libri2Mix and VCTK2Mix (retrained separator and mixture-ratio predictor per chunk size).}
\label{tab:meanflow_retrained}
\footnotesize
\renewcommand{\arraystretch}{0.95}
\setlength{\tabcolsep}{3pt}
\begin{tabular*}{\textwidth}{@{\extracolsep{\fill}}llcccccccc@{}}
\hline
Dataset / Cond. & Chunk & PESQ $\uparrow$ & ESTOI $\uparrow$ & SI-SDR $\uparrow$ & DNSMOS $\uparrow$ & P.808 MOS $\uparrow$ & NISQA $\uparrow$ & WER $\downarrow$ & WavLM / WeSpk SIM $\uparrow$ \\
\hline
\textbf{Libri2Mix} & 1024~ms & 1.95 & 0.78 & 9.97 & 2.99 & 3.34 & 3.34 & 9.13\% & 0.959 / 0.874 \\
\textbf{(Noisy)} & 512~ms & 1.69 & 0.72 & 7.88 & 2.85 & 3.23 & 2.90 & 12.85\% & 0.946 / 0.852 \\
 & 256~ms & 1.37 & 0.61 & 5.30 & 2.55 & 2.93 & 2.18 & 20.34\% & 0.921 / 0.811 \\
 & 128~ms & 1.18 & 0.48 & 1.51 & 2.22 & 2.78 & 1.51 & 34.77\% & 0.894 / 0.759 \\
\noalign{\vskip 1pt{\color[gray]{0.55}\hrule height 0.3pt}\vskip 1pt}
\textbf{Libri2Mix} & 1024~ms & 3.03 & 0.91 & 13.98 & 3.18 & 3.65 & 3.80 & 3.84\% & 0.985 / 0.956 \\
\textbf{(Clean)} & 512~ms & 2.66 & 0.88 & 12.20 & 3.14 & 3.59 & 3.62 & 5.57\% & 0.981 / 0.947 \\
 & 256~ms & 2.13 & 0.82 & 9.75 & 3.01 & 3.46 & 3.21 & 7.65\% & 0.970 / 0.928 \\
 & 128~ms & 1.67 & 0.74 & 7.34 & 2.77 & 3.29 & 2.55 & 10.50\% & 0.958 / 0.908 \\
\noalign{\vskip 1pt{\color[gray]{0.55}\hrule height 0.3pt}\vskip 1pt}
\textbf{VCTK2Mix} & 1024~ms & 1.61 & 0.56 & 7.10 & 2.80 & 3.15 & 3.12 & 18.68\% & 0.912 / 0.845 \\
 & 512~ms & 1.54 & 0.53 & 6.35 & 2.74 & 3.08 & 2.92 & 21.08\% & 0.900 / 0.826 \\
\hline
\end{tabular*}
\end{table*}

\section{SI-SDR for Codec-Based Language Models}
\label{sec:supp_lm_sisdr}

Complementing Tables~I--III of the main paper, Table~\ref{tab:codec_lm_sisdr} reports SI-SDR on the exact same outputs for UniSE~\cite{yan2026unise}, LLaSE-G1~\cite{kang2025llase}, Metis-TSE~\cite{wang2025metis}, and LauraTSE~\cite{tang2025lauratse}.

\begin{table}[!t]
\centering
\caption{SI-SDR (dB) for codec-based language models ($^{\dagger}$released checkpoint, $n=1{,}990$).}
\label{tab:codec_lm_sisdr}
\footnotesize
\renewcommand{\arraystretch}{1.0}
\setlength{\tabcolsep}{2pt}
\begin{tabular*}{\columnwidth}{@{\extracolsep{\fill}}lcccc@{}}
\hline
System & Chunk & \begin{tabular}[c]{@{}c@{}}Libri2Mix\\Noisy\end{tabular} & \begin{tabular}[c]{@{}c@{}}Libri2Mix\\Clean\end{tabular} & VCTK2Mix \\
\hline
\textbf{UniSE} & Offline & -24.88 & -23.69 & -20.66 \\
\textbf{LLaSE-G1} & Offline & -32.16 & -31.25 & -28.06 \\
\textbf{Metis-TSE} & Offline & -35.25 & -34.46 & -29.65 \\
\hline
\textbf{LauraTSE} & Offline & -24.48 & -20.93 & -25.72$^{\dagger}$ \\
 & 1024 ms & -26.60 & -23.99 & -- \\
 & 512 ms & -28.26 & -25.66 & -- \\
 & 256 ms & -30.14 & -27.66 & -- \\
 & 128 ms & -33.40 & -30.33 & -- \\
 & 64 ms & -37.63 & -32.95 & -- \\
\hline
\end{tabular*}
\end{table}

Across all three test sets, every codec-based model yields strongly negative SI-SDR between $-20.66$ and $-37.63$~dB despite competitive DNSMOS and NISQA scores in the main tables. For LauraTSE, shortening the chunk from offline to 64~ms degrades SI-SDR monotonically from $-24.48$ to $-37.63$~dB on noisy Libri2Mix and from $-20.93$ to $-32.95$~dB on clean Libri2Mix, consistent with the larger duration error at 512~ms than offline in Table~IV.

\section{LauraTSE Checkpoints on VCTK2Mix}
\label{sec:supp_lauratse_vctk}

Table~\ref{tab:vctk_lauratse_ckpts} compares three offline LauraTSE~\cite{tang2025lauratse} checkpoints on VCTK2Mix: the authors' released checkpoint (reported in Table~III), our clean-retrained checkpoint, and our WHAM!-trained noisy checkpoint.

\begin{table*}[!b]
\centering
\caption{Offline LauraTSE checkpoints on VCTK2Mix (PESQ and SI-SDR averaged over scorable non-empty outputs out of 2,000; all other metrics over all 2,000 pairs).}
\label{tab:vctk_lauratse_ckpts}
\footnotesize
\renewcommand{\arraystretch}{1.02}
\setlength{\tabcolsep}{2.5pt}
\begin{tabular*}{\textwidth}{@{\extracolsep{\fill}}lcccccccc@{}}
\hline
Checkpoint & PESQ $\uparrow$ & ESTOI $\uparrow$ & SI-SDR $\uparrow$ & DNSMOS $\uparrow$ & \begin{tabular}[c]{@{}c@{}}P.808\\MOS $\uparrow$\end{tabular} & WER $\downarrow$ & \begin{tabular}[c]{@{}c@{}}WavLM / WeSpk\\SIM $\uparrow$\end{tabular} & \begin{tabular}[c]{@{}c@{}}Scorable\\(PESQ / SI-SDR)\end{tabular} \\
\hline
\textbf{Official} & 1.58 & 0.34 & -25.72 & 2.64 & 3.06 & 38.07\% & 0.83 / 0.75 & 1,906 / 1,990 \\
\textbf{Clean (retrained)} & 1.53 & 0.27 & -29.52 & 2.88 & 3.22 & 36.54\% & 0.87 / 0.76 & 1,975 / 2,000 \\
\textbf{Noisy (retrained)} & 1.60 & 0.29 & -23.19 & 2.63 & 3.00 & 61.94\% & 0.72 / 0.69 & 1,334 / 1,458 \\
\hline
\end{tabular*}
\end{table*}

Recall that VCTK2Mix splits its 2,000 test mixtures equally between CHiME-3 and DEMAND background noise (1,000 mixtures each). Although our WHAM!-trained noisy checkpoint performs well on the CHiME-3 subset (30.77\% WER, 983/1,000 non-empty outputs), it suffers decoding collapse on the DEMAND subset (475/1,000 non-empty outputs, 92.27\% WER), raising overall WER to 61.94\%. By contrast, both the official and clean-retrained checkpoints remain stable across both noise subsets (1,990 and 2,000 non-empty outputs; 38.07\% and 36.54\% WER), with the official checkpoint achieving higher PESQ and ESTOI and the clean-retrained checkpoint attaining slightly higher DNSMOS, speaker similarity, and lower WER. Because the authors' official checkpoint avoids the DEMAND collapse of the noisy-retrained model and offers strong, reproducible performance without retraining discrepancies, we report it in Table~III of the main paper.

\section{Step-Count Efficiency and Quality Analysis}
\label{sec:supp_nfe}

Table~\ref{tab:supp_nfe_tradeoff} evaluates 512-ms Stage~2 StreamFlowTSE across $\mathrm{NFE}\in\{8,4,2,1\}$ on noisy Libri2Mix, reporting both streaming efficiency (under the Fig.~3 benchmark) and extraction quality. We compare three protocols at each step count: evaluating the default 8-step checkpoint directly without retraining (Fixed), fine-tuning a separate Stage~2 checkpoint at each lower step count (Matched; identical to Fixed at $\mathrm{NFE}=8$), and training a single Stage~2 model with randomized NFE across $\{1,2,4,8\}$ (Random).

\begin{table*}[!t]
\centering
\caption{Streaming efficiency and noisy Libri2Mix quality of 512-ms Stage~2 StreamFlowTSE across $\mathrm{NFE}\in\{8,4,2,1\}$ (best per NFE bolded).}
\label{tab:supp_nfe_tradeoff}
\footnotesize
\renewcommand{\arraystretch}{0.95}
\setlength{\tabcolsep}{3pt}
\begin{tabular*}{\textwidth}{@{\extracolsep{\fill}}lcccccccc@{}}
\hline
Protocol & PESQ $\uparrow$ & ESTOI $\uparrow$ & SI-SDR $\uparrow$ & DNSMOS $\uparrow$ & \begin{tabular}[c]{@{}c@{}}P.808\\MOS $\uparrow$\end{tabular} & NISQA $\uparrow$ & WER $\downarrow$ & \begin{tabular}[c]{@{}c@{}}WavLM / WeSpk\\SIM $\uparrow$\end{tabular} \\
\hline
\multicolumn{9}{l}{\textbf{NFE = 8}\quad\textit{(Compute: 55.9~ms,\quad First-out: 567.9~ms,\quad RTF: 0.126)}} \\
\quad Fixed / Matched & \textbf{2.32} & \textbf{0.83} & \textbf{12.90} & \textbf{3.30} & \textbf{3.75} & \textbf{4.22} & 8.61\% & \textbf{0.972} / 0.892 \\
\quad Random & 2.30 & \textbf{0.83} & 12.80 & 3.29 & 3.69 & 4.08 & \textbf{8.44\%} & 0.971 / \textbf{0.894} \\
\noalign{\vskip 1pt{\color[gray]{0.55}\hrule height 0.3pt}\vskip 1pt}
\multicolumn{9}{l}{\textbf{NFE = 4}\quad\textit{(Compute: 30.6~ms,\quad First-out: 542.6~ms,\quad RTF: 0.072)}} \\
\quad Fixed & \textbf{2.33} & 0.82 & 12.84 & 3.25 & 3.64 & 3.90 & \textbf{7.97\%} & 0.971 / \textbf{0.894} \\
\quad Matched & \textbf{2.33} & \textbf{0.83} & \textbf{12.95} & \textbf{3.29} & \textbf{3.73} & \textbf{4.12} & 8.15\% & \textbf{0.972} / 0.892 \\
\quad Random & 2.32 & 0.82 & 12.90 & 3.28 & 3.71 & 4.10 & 8.14\% & 0.971 / 0.892 \\
\noalign{\vskip 1pt{\color[gray]{0.55}\hrule height 0.3pt}\vskip 1pt}
\multicolumn{9}{l}{\textbf{NFE = 2}\quad\textit{(Compute: 17.9~ms,\quad First-out: 529.9~ms,\quad RTF: 0.045)}} \\
\quad Fixed & 2.30 & \textbf{0.82} & 12.84 & 3.22 & 3.61 & 3.91 & \textbf{7.56\%} & 0.969 / 0.887 \\
\quad Matched & 2.32 & \textbf{0.82} & \textbf{12.95} & \textbf{3.28} & \textbf{3.70} & \textbf{4.00} & 7.70\% & \textbf{0.971} / \textbf{0.890} \\
\quad Random & \textbf{2.33} & \textbf{0.82} & 12.90 & 3.25 & 3.67 & 3.98 & 7.70\% & 0.970 / \textbf{0.890} \\
\noalign{\vskip 1pt{\color[gray]{0.55}\hrule height 0.3pt}\vskip 1pt}
\multicolumn{9}{l}{\textbf{NFE = 1}\quad\textit{(Compute: 11.6~ms,\quad First-out: 523.6~ms,\quad RTF: 0.031)}} \\
\quad Fixed & 2.22 & \textbf{0.81} & 12.70 & 3.15 & 3.54 & \textbf{3.80} & \textbf{7.29\%} & 0.966 / 0.877 \\
\quad Matched & 2.23 & \textbf{0.81} & \textbf{12.75} & \textbf{3.22} & \textbf{3.67} & 3.76 & 7.59\% & \textbf{0.969} / \textbf{0.885} \\
\quad Random & \textbf{2.26} & \textbf{0.81} & 12.74 & 3.18 & 3.59 & 3.76 & 7.39\% & 0.968 / \textbf{0.885} \\
\hline
\end{tabular*}
\end{table*}

Three practical takeaways emerge from Table~\ref{tab:supp_nfe_tradeoff}. First, on the Fixed checkpoint, reducing NFE from 8 to 1 yields a 4.1$\times$ RTF speedup and reveals a clear quality--recognition trade-off: perceptual quality peaks at $\mathrm{NFE}=8$, fidelity and speaker similarity stay nearly flat down to $\mathrm{NFE}=2$, and WER improves steadily with fewer steps. Second, at $\mathrm{NFE}=4$ and $2$, Matched lower-NFE fine-tuning recovers most of the perceptual loss while preserving lower WER and slightly higher SI-SDR than Fixed $\mathrm{NFE}=8$; in particular, Matched $\mathrm{NFE}=4$ cuts RTF by 43\% while matching or surpassing Fixed $\mathrm{NFE}=8$ in PESQ, ESTOI, SI-SDR, and WER. Third, the single Random model captures most of those lower-step gains across $\mathrm{NFE}=4$ and $2$, enabling runtime step selection from one checkpoint with only a modest trade-off at $\mathrm{NFE}=8$. The same trade-off holds out of domain on VCTK2Mix, where Matched $\mathrm{NFE}=2$ and $1$ outperform Fixed $\mathrm{NFE}=8$ in SI-SDR (11.41--11.44 vs.\ 11.20~dB) and WER (12.40--12.43\% vs.\ 13.73\%) while $\mathrm{NFE}=8$ retains higher PESQ and NISQA.

Table~\ref{tab:supp_nfe_stage1_clean} extends all three protocols to clean 512-ms Libri2Mix and mirrors the noisy trends: perceptual quality peaks at $\mathrm{NFE}=8$ while WER generally improves at lower step counts, Matched fine-tuning recovers nearly all perceptual quality at $\mathrm{NFE}=4$ and $2$ with SI-SDR exceeding 18.0~dB, and the single Random model retains most of that recovery without per-NFE retraining.

\begin{table*}[!t]
\centering
\caption{Clean Libri2Mix quality of 512-ms Stage~2 StreamFlowTSE across $\mathrm{NFE}\in\{8,4,2,1\}$ (best per NFE bolded).}
\label{tab:supp_nfe_stage1_clean}
\footnotesize
\renewcommand{\arraystretch}{0.95}
\setlength{\tabcolsep}{3pt}
\begin{tabular*}{\textwidth}{@{\extracolsep{\fill}}lcccccccc@{}}
\hline
Protocol & PESQ $\uparrow$ & ESTOI $\uparrow$ & SI-SDR $\uparrow$ & DNSMOS $\uparrow$ & \begin{tabular}[c]{@{}c@{}}P.808\\MOS $\uparrow$\end{tabular} & NISQA $\uparrow$ & WER $\downarrow$ & \begin{tabular}[c]{@{}c@{}}WavLM / WeSpk\\SIM $\uparrow$\end{tabular} \\
\hline
\multicolumn{9}{l}{\textbf{NFE = 8}} \\
\quad Fixed / Matched & \textbf{3.27} & \textbf{0.92} & \textbf{17.95} & \textbf{3.27} & \textbf{3.73} & \textbf{4.07} & \textbf{3.95\%} & \textbf{0.986} / \textbf{0.955} \\
\quad Random & 3.22 & \textbf{0.92} & 17.77 & 3.26 & 3.72 & 4.00 & 4.07\% & \textbf{0.986} / \textbf{0.955} \\
\noalign{\vskip 1pt{\color[gray]{0.55}\hrule height 0.3pt}\vskip 1pt}
\multicolumn{9}{l}{\textbf{NFE = 4}} \\
\quad Fixed & 3.21 & \textbf{0.92} & 17.89 & 3.24 & 3.69 & 3.86 & 3.96\% & \textbf{0.986} / \textbf{0.956} \\
\quad Matched & \textbf{3.26} & \textbf{0.92} & \textbf{18.05} & \textbf{3.27} & \textbf{3.73} & \textbf{4.03} & \textbf{3.92\%} & \textbf{0.986} / 0.955 \\
\quad Random & 3.24 & \textbf{0.92} & 17.94 & 3.26 & 3.72 & \textbf{4.03} & 4.04\% & \textbf{0.986} / 0.955 \\
\noalign{\vskip 1pt{\color[gray]{0.55}\hrule height 0.3pt}\vskip 1pt}
\multicolumn{9}{l}{\textbf{NFE = 2}} \\
\quad Fixed & 3.18 & 0.91 & 17.95 & 3.23 & 3.69 & 3.87 & 3.88\% & 0.985 / \textbf{0.955} \\
\quad Matched & \textbf{3.23} & \textbf{0.92} & \textbf{18.08} & \textbf{3.26} & \textbf{3.71} & \textbf{3.98} & \textbf{3.83\%} & \textbf{0.986} / \textbf{0.955} \\
\quad Random & 3.22 & 0.91 & 17.98 & 3.25 & \textbf{3.71} & 3.97 & 4.00\% & \textbf{0.986} / \textbf{0.955} \\
\noalign{\vskip 1pt{\color[gray]{0.55}\hrule height 0.3pt}\vskip 1pt}
\multicolumn{9}{l}{\textbf{NFE = 1}} \\
\quad Fixed & 3.08 & \textbf{0.91} & 17.86 & 3.21 & 3.65 & 3.80 & 3.80\% & \textbf{0.985} / 0.955 \\
\quad Matched & \textbf{3.14} & \textbf{0.91} & \textbf{17.99} & \textbf{3.23} & \textbf{3.68} & \textbf{3.84} & \textbf{3.78\%} & \textbf{0.985} / \textbf{0.956} \\
\quad Random & 3.13 & \textbf{0.91} & 17.94 & \textbf{3.23} & 3.67 & 3.83 & 3.90\% & \textbf{0.985} / \textbf{0.956} \\
\hline
\end{tabular*}
\end{table*}

\section{Stage 2 Leave-One-Out Auxiliary-Loss Ablation}
\label{sec:supp_loo}

To complement Table~VI in the main paper, Table~\ref{tab:supp_loo} isolates each of the five Stage~2 waveform-level auxiliary losses via leave-one-out fine-tuning from the same 512-ms noisy Stage~1 checkpoint. Omitting SI-SDR causes the broadest degradation across fidelity, recognition, and quality; omitting HuBERT primarily lowers PESQ; omitting speaker similarity lowers WeSpeaker SIM; and omitting DNSMOS~P.835 or P.808~MOS degrades non-intrusive quality.

\begin{table*}[!t]
\centering
\caption{Stage~2 leave-one-out auxiliary-loss ablation on noisy Libri2Mix at 512~ms.}
\label{tab:supp_loo}
\footnotesize
\renewcommand{\arraystretch}{1.0}
\setlength{\tabcolsep}{3pt}
\begin{tabular*}{\textwidth}{@{\extracolsep{\fill}}lcccccccc@{}}
\hline
\multicolumn{1}{@{\extracolsep{\fill}}c}{Variant} & PESQ $\uparrow$ & ESTOI $\uparrow$
& SI-SDR $\uparrow$ & DNSMOS $\uparrow$
& \begin{tabular}[c]{@{}c@{}}P.808\\MOS $\uparrow$\end{tabular} & NISQA $\uparrow$ & WER $\downarrow$
& \begin{tabular}[c]{@{}c@{}}WavLM / WeSpk\\SIM $\uparrow$\end{tabular} \\
\hline
StreamFlowTSE & \textbf{2.32} & \textbf{0.83} & \textbf{12.90} & \textbf{3.30} & 3.75 & \textbf{4.22} & 8.61\% & \textbf{0.972} / 0.892 \\
\noalign{\vskip 1pt{\color[gray]{0.55}\hrule height 0.3pt}\vskip 1pt}
Without HuBERT & 2.24 & \textbf{0.83} & 12.88 & 3.29 & \textbf{3.80} & 4.21 & 8.56\% & 0.971 / 0.888 \\
Without SI-SDR & 2.25 & 0.82 & 12.57 & 3.26 & 3.66 & 3.86 & 8.67\% & 0.970 / \textbf{0.893} \\
Without speaker similarity & 2.31 & 0.82 & 12.86 & 3.28 & 3.71 & 4.18 & 8.48\% & 0.970 / 0.883 \\
Without DNSMOS P.835 & \textbf{2.32} & \textbf{0.83} & \textbf{12.90} & 3.26 & 3.72 & 4.13 & 8.43\% & \textbf{0.972} / 0.892 \\
Without P.808 MOS & \textbf{2.32} & 0.82 & 12.86 & 3.27 & 3.62 & 3.93 & \textbf{8.40\%} & 0.971 / 0.892 \\
\hline
\end{tabular*}
\end{table*}

\section{Model Complexity: Parameters, GMAC/s, and RTF}
\label{sec:supp_complexity}

Table~\ref{tab:supp_complexity} summarizes unique inference parameters (excluding training-only modules), compute (GMAC/s), and RTX~5090 RTF (under the 50-mixture, batch-size-1 benchmark of Fig.~3) for StreamFlowTSE and all seven baselines. GMAC/s is profiled on a 5-s noisy mixture with a 3-s enrollment at 16~kHz across the full inference pipeline (enrollment encoding, sampling, and waveform decoding; excluding FFT and elementwise operations) and normalized by the 5-s duration.

\begin{table}[!t]
\centering
\caption{Model parameters, compute (GMAC/s), and RTX~5090 RTF on 50 noisy Libri2Mix test mixtures.}
\label{tab:supp_complexity}
\footnotesize
\renewcommand{\arraystretch}{0.90}
\setlength{\tabcolsep}{2.5pt}
\begin{tabular*}{\columnwidth}{@{\extracolsep{\fill}}llrrr@{}}
\hline
System & Mode / Chunk & \begin{tabular}[c]{@{}r@{}}Params\\(M) $\downarrow$\end{tabular} & GMAC/s $\downarrow$ & RTF $\downarrow$ \\
\hline
\textbf{WeSep} & Offline & 29.8 & 43.3 & 0.021 \\
 & Causal & 27.2 & 33.1 & 0.616 \\
\textbf{UniSE} & Offline & 350.7 & 53.2 & 0.234 \\
\textbf{LLaSE-G1} & Offline & 1,575.3 & 71.4 & 0.007 \\
\textbf{Metis-TSE} & Offline & 2,221.0 & 2,496.3 & 0.235 \\
\textbf{SoloSpeech} & Offline (200~DDIM) & 595.2 & 17,959.7 & 1.056 \\
\noalign{\vskip 1pt{\color[gray]{0.55}\hrule height 0.3pt}\vskip 1pt}
\textbf{LauraTSE} & Offline & 134.4 & 699.4 & 0.179 \\
 & 1024~ms & & 558.4 & 0.193 \\
 & 512~ms & & 580.0 & 0.223 \\
 & 256~ms & & 643.8 & 0.267 \\
 & 128~ms & & 787.7 & 0.361 \\
 & 64~ms & & 929.6 & 0.661 \\
\noalign{\vskip 1pt{\color[gray]{0.55}\hrule height 0.3pt}\vskip 1pt}
\textbf{MeanFlowTSE} & Offline & 359.2 & 79.9 & 0.010 \\
\quad (NFE=1) & 1024~ms & & 199.1 & 0.015 \\
 & 512~ms & & 397.4 & 0.028 \\
 & 256~ms & & 794.0 & 0.054 \\
 & 128~ms & & 1,587.2 & 0.106 \\
 & 64~ms & & 3,133.9 & 0.207 \\
\noalign{\vskip 1pt{\color[gray]{0.55}\hrule height 0.3pt}\vskip 1pt}
\textbf{StreamFlowTSE} & 1024~ms & 403.0 & 1,574.3 & 0.075 \\
\quad (NFE=8) & 512~ms & & 2,863.7 & 0.126 \\
 & 256~ms & & 5,446.4 & 0.229 \\
 & 128~ms & & 10,613.4 & 0.444 \\
 & 64~ms & & 20,689.7 & 0.867 \\
\quad (NFE=1) & 1024~ms & & 200.5 & 0.021 \\
 & 512~ms & & 364.4 & 0.031 \\
 & 256~ms & & 693.1 & 0.055 \\
 & 128~ms & & 1,350.8 & 0.106 \\
 & 64~ms & & 2,633.3 & 0.199 \\
\hline
\end{tabular*}
\end{table}

Two trends stand out from Table~\ref{tab:supp_complexity}. First, StreamFlowTSE sits in the middle of the generative baselines in model size---about 12\% above MeanFlowTSE and well below SoloSpeech, LLaSE-G1, and Metis-TSE. Second, GMAC/s diverges sharply from measured RTF across architectures: although 512-ms StreamFlowTSE ($\mathrm{NFE}=8$) has higher GMAC/s due to eight-step integration over dual 1.024-s histories, its parallel dense chunk operations run 1.8$\times$ faster in RTF than autoregressive 512-ms LauraTSE and 4.9$\times$ faster than fine-grained 32-ms causal WeSep. Moreover, at $\mathrm{NFE}=1$, StreamFlowTSE executes fewer GMAC/s than 3-s sliding-window MeanFlowTSE across 64--512~ms and matches or lowers its RTF at 64--128~ms (while reducing 512-ms RTF by 4.1$\times$ to 0.031 and still surpassing all 512-ms streaming baselines in SI-SDR and WER; Table~\ref{tab:supp_nfe_tradeoff}).

\section{Role-Aware Identity Adaptation Diagnostics}
\label{sec:supp_role_diag}

To verify that the role head detects separation errors in the history, Table~\ref{tab:supp_role_diag} probes its predictions on the paired emitted-speech ($y$) and mixture-residual ($r$) streams under normal versus interferer-substituted history on noisy Libri2Mix test trials of at least 5.12~s: 512-ms Stage~1 and Stage~2 (1,000 trials) and 128-ms Stage~2 (400 trials). Specifically, to simulate a speaker-swap error, we replace the extracted-speech history with the interfering speech over 1.024--2.048~s and record the predicted target/interferer/noise probabilities at $\tau=2.048$~s, when the substituted audio fills the 1.024-s evidence window.

\begin{table}[!t]
\centering
\caption{Mean role-head probabilities (T / I / N) at $\tau=2.048$~s under normal versus interferer-substituted history (boldface highlights the role probability of interest).}
\label{tab:supp_role_diag}
\footnotesize
\renewcommand{\arraystretch}{1.0}
\setlength{\tabcolsep}{2.5pt}
\begin{tabular*}{\columnwidth}{@{\extracolsep{\fill}}llcc@{}}
\hline
Model & History & Emitted $y$ (T / I / N) & Residual $r$ (T / I / N) \\
\hline
\textbf{Stage~1} & Normal & \textbf{0.98} / 0.02 / 0.00 & 0.04 / 0.64 / 0.32 \\
(512~ms) & Interferer & 0.08 / \textbf{0.92} / 0.00 & \textbf{0.66} / 0.04 / 0.29 \\
\noalign{\vskip 1pt{\color[gray]{0.55}\hrule height 0.3pt}\vskip 1pt}
\textbf{Stage~2} & Normal & \textbf{0.93} / 0.01 / 0.06 & 0.01 / 0.07 / 0.92 \\
(512~ms) & Interferer & 0.17 / \textbf{0.82} / 0.01 & \textbf{0.26} / 0.01 / 0.73 \\
\noalign{\vskip 1pt{\color[gray]{0.55}\hrule height 0.3pt}\vskip 1pt}
\textbf{Stage~2} & Normal & \textbf{0.92} / 0.04 / 0.05 & 0.03 / 0.27 / 0.71 \\
(128~ms) & Interferer & 0.08 / \textbf{0.91} / 0.01 & \textbf{0.47} / 0.02 / 0.51 \\
\hline
\end{tabular*}
\end{table}

Under normal history, the role head consistently identifies emitted speech $y$ as target and assigns near-zero target probability to residual $r$. Under interferer substitution, it instead flags $y$ as interferer and shifts target probability onto $r$. Both the 512- and 128-ms Stage~2 models remain sensitive to speaker substitution. For the 512-ms model, substituting the interferer raises the mean interferer probability for $y$ from 0.01 to 0.82 and the mean target probability for $r$ from 0.01 to 0.26. Consistent with these role shifts, active adaptation in the 512-ms Stage~1 probe maintains higher SI-SDR than static FiLM both immediately after the swap (2.048--2.560~s: 12.23 vs.\ 11.70~dB) and over the subsequent utterance (2.048--5.12~s: 11.85 vs.\ 11.63~dB).

\section{Comparison with StarTSE and LTR}
\label{sec:supp_startse}

Table~\ref{tab:supp_startse} compares StreamFlowTSE against two streaming codec-based extractors on clean Libri2Mix: StarTSE~\cite{peng2026startse} (with its DPO follow-up~\cite{peng2026dpotse}) and the concurrent LTR~\cite{li2026ltr}. Because no public checkpoints are available for StarTSE or StarTSE+DPO, we quote their published scores, where PESQ, ESTOI, SI-SDR, P.808~MOS, and RTX~5090 timings are unavailable and WER is not directly comparable (measured with Whisper large-v3 under an unspecified utterance subset and evaluation protocol). Because LTR releases only a clean-trained checkpoint (trained on LibriSpeech-460 and LibriTTS mixtures) without training code, we restrict extraction quality to clean Libri2Mix and evaluate it under the same protocol as StreamFlowTSE in Table~II.

\begin{table*}[!t]
\centering
\caption{Clean Libri2Mix quality and RTX~5090 streaming efficiency comparing StreamFlowTSE ($^{\ddagger}$two Euler steps, eight otherwise) with StarTSE (published scores) and LTR (released checkpoint).}
\label{tab:supp_startse}
\footnotesize
\renewcommand{\arraystretch}{1.05}
\setlength{\tabcolsep}{1pt}
\begin{tabular*}{\textwidth}{@{\extracolsep{\fill}}ll*{10}{c}@{}}
\hline
System & Chunk & PESQ $\uparrow$ & ESTOI $\uparrow$ & SI-SDR $\uparrow$ & DNSMOS $\uparrow$ & \begin{tabular}[c]{@{}c@{}}P.808\\MOS $\uparrow$\end{tabular} & NISQA $\uparrow$ & WER $\downarrow$ & \begin{tabular}[c]{@{}c@{}}WavLM / WeSpk\\SIM $\uparrow$\end{tabular} & \begin{tabular}[c]{@{}c@{}}First-out\\(ms) $\downarrow$\end{tabular} & RTF $\downarrow$ \\
\hline
\textbf{StarTSE}~\cite{peng2026startse} & 800~ms & -- & -- & -- & 3.22 & -- & 3.59 & 13.3\% & 0.961 / 0.847 & -- & -- \\
 & 560~ms & -- & -- & -- & 3.12 & -- & 3.28 & 13.8\% & 0.959 / 0.847 & -- & -- \\
 & 400~ms & -- & -- & -- & 3.01 & -- & 2.89 & 15.2\% & 0.958 / 0.840 & -- & -- \\
 & 160~ms & -- & -- & -- & 2.43 & -- & 1.88 & 22.9\% & 0.941 / 0.797 & -- & -- \\
\quad + DPO~\cite{peng2026dpotse} & 560~ms & -- & -- & -- & 3.12 & -- & -- & 12.3\% & 0.965 / 0.853 & -- & -- \\
\noalign{\vskip 1pt{\color[gray]{0.55}\hrule height 0.3pt}\vskip 1pt}
\textbf{LTR}~\cite{li2026ltr} & 800~ms & 1.98 & 0.80 & $-7.01$ & 3.33 & 3.85 & 4.13 & 5.66\% & 0.972 / 0.876 & 983.5 & 0.239 \\
 & 560~ms & 1.97 & 0.80 & $-7.08$ & 3.33 & 3.85 & 4.13 & 6.13\% & 0.972 / 0.875 & 699.3 & 0.255 \\
 & 400~ms & 1.96 & 0.80 & $-7.06$ & 3.33 & 3.85 & 4.13 & 6.62\% & 0.972 / 0.875 & 508.9 & 0.285 \\
 & 160~ms & 1.90 & 0.79 & $-7.28$ & 3.33 & 3.84 & 4.13 & 9.01\% & 0.971 / 0.872 & 240.6 & 0.391 \\
\noalign{\vskip 1pt{\color[gray]{0.55}\hrule height 0.3pt}\vskip 1pt}
\textbf{StreamFlowTSE} & 1024~ms & 3.36 & 0.92 & 18.55 & 3.28 & 3.75 & 4.11 & 3.77\% & 0.987 / 0.957 & 1085.5 & 0.075 \\
 & 512~ms & 3.27 & 0.92 & 17.95 & 3.27 & 3.73 & 4.07 & 3.95\% & 0.986 / 0.955 & 567.9 & 0.126 \\
 & 256~ms & 3.15 & 0.91 & 17.32 & 3.26 & 3.72 & 4.02 & 3.97\% & 0.985 / 0.952 & 308.4 & 0.229 \\
 & 128~ms & 2.98 & 0.90 & 16.33 & 3.23 & 3.67 & 3.86 & 4.67\% & 0.983 / 0.949 & 179.7 & 0.444 \\
 & 64~ms$^{\ddagger}$ & 2.83 & 0.89 & 15.76 & 3.20 & 3.64 & 3.70 & 4.92\% & 0.981 / 0.947 & 79.3 & 0.294 \\
\hline
\end{tabular*}
\end{table*}

Against StarTSE and StarTSE+DPO, StreamFlowTSE attains higher DNSMOS and speaker similarity across comparable chunk sizes, along with higher NISQA than StarTSE; whereas StarTSE degrades steeply as chunks shorten (NISQA dropping from 3.59 to 1.88 at 160~ms), even 128-ms StreamFlowTSE surpasses 800-ms StarTSE on every comparable metric. Against LTR, StreamFlowTSE delivers substantially stronger waveform fidelity, intelligibility, recognition accuracy, and speaker identity across all operating points: even at 64~ms, it outperforms 800-ms LTR on every reference-based, ASR, and speaker-similarity metric (e.g., 4.92\% vs.\ 5.66\% WER), and at 512 vs.\ 560~ms widens the lead to 3.95\% vs.\ 6.13\% WER and 0.955 vs.\ 0.875 WeSpeaker similarity. Because LTR transcribes the target chunkwise and resynthesizes speech with a codec TTS decoder rather than extracting it directly from the mixture, its non-intrusive scores (DNSMOS, P.808~MOS, and NISQA) remain nearly flat across chunk sizes and slightly exceed StreamFlowTSE, while trailing in intelligibility, recognition accuracy, and speaker similarity.

Streaming latency and RTF are measured under the same 50-mixture RTX~5090 protocol as Fig.~3 (with StreamFlowTSE using two Euler steps at 64~ms and eight elsewhere, and LTR evaluated at its official chunk presets). At comparable chunks (512 vs.\ 560~ms), StreamFlowTSE emits its first audio 131.4~ms earlier and runs at half the RTF (0.126 vs.\ 0.255); at the lowest latencies, 64-ms StreamFlowTSE emits 3.0$\times$ earlier than 160-ms LTR (79.3 vs.\ 240.6~ms) with lower RTF (0.294 vs.\ 0.391). Finally, neither StarTSE nor LTR reports noisy-mixture results; in our clean-to-noisy comparisons (Tables~I and~II), codec-LM extractors lose far more recognition accuracy under noise than StreamFlowTSE (at 512~ms, WER rises by 21.4 percentage points for LauraTSE versus 4.7 points for StreamFlowTSE).

\bibliographystyle{IEEEtran}
\bibliography{references}

%% file: sections/00_abstract.tex
\begin{abstract}
Streaming target speaker extraction (TSE) isolates an enrolled speaker causally from overlapping speech and background noise. While generative models improve perceptual quality over discriminative extractors, existing streaming codec language models often degrade in intelligibility and recognition accuracy on short chunks, whereas flow-based extractors remain limited to offline processing. We propose StreamFlowTSE, a streaming rectified-flow framework that directly refines buffered complex mixture chunks into target speech. To sustain acoustic continuity and speaker consistency across chunk boundaries, StreamFlowTSE conditions on bounded causal histories and introduces a role-aware identity adaptation module that dynamically refines speaker conditioning using past extracted speech and the remaining mixture residual. A two-stage training strategy bridges the gap between clean training context and imperfect streaming histories while aligning perceptual quality, fidelity, and speaker identity. Experiments on clean and noisy Libri2Mix across chunk latencies from 64 to 1,024~ms, as well as zero-shot out-of-domain VCTK2Mix, show that StreamFlowTSE consistently outperforms chunk-matched streaming baselines in waveform fidelity, perceptual quality, and recognition while maintaining strong intelligibility and speaker consistency and running faster than real time.
\end{abstract}

%% file: sections/01_introduction.tex
\section{Introduction}
\label{sec:introduction}

\IEEEPARstart{T}{arget} speaker extraction (TSE) isolates an enrolled speaker's voice from mixtures containing competing talkers and background noise~\cite{zmolikova2023overview}. Interactive communication and live automatic speech recognition (ASR) require causal streaming operation, where each chunk must be recovered solely from the enrollment, the currently buffered mixture chunk, and past observations. Discriminative TSE systems directly estimate spectral masks or waveforms~\cite{zmolikova2019speakerbeam,wang2019voicefilter,xu2020spex,ge2020spexplus}, and causal variants enable low-latency deployment~\cite{wang2020voicefilterlite,giri2021personalizedpercepnet,sato2024speakerbeamss,zhang2026wesep}. Without an explicit clean-speech prior, however, severe overlap and noise often cause over-suppression artifacts and residual interference. This degradation worsens under causal streaming, where future context is unavailable.

Generative TSE addresses this limitation by reconstructing target speech under learned speech priors. Diffusion models such as DiffSpEx~\cite{nguyen2023diffspex} and SoloSpeech~\cite{wang2025solospeech} achieve high perceptual quality, yet utterance-level processing and multi-step sampling prevent low-latency streaming. Autoregressive codec language models, including LauraTSE~\cite{tang2025lauratse} and StarTSE~\cite{peng2026startse}, support causal token generation, but discrete token decoding leaves short chunks prone to timing drift, empty outputs, and high recognition error. Flow matching~\cite{lipman2023flowmatching} instead enables direct continuous transport, as demonstrated in offline MeanFlowTSE~\cite{shimizu2025meanflowtse} and AlphaFlowTSE~\cite{li2026alphaflowtse}. Extending flow-based TSE to streaming operation, however, is non-trivial. Processing short chunks independently discards cross-boundary acoustic context and weakens target-speaker consistency, leading to severe degradation at low latencies. Conversely, feeding past outputs back as context introduces a train--inference mismatch, where early extraction errors can accumulate across chunks and cause speaker drift.

To bridge this gap, we propose \textbf{StreamFlowTSE}\footnote{Audio samples: \url{https://jinming00.github.io/StreamFlowTSE/}}, a streaming rectified-flow~\cite{liu2023rectifiedflow} framework for causal target speaker extraction. Rather than decoding discrete tokens, StreamFlowTSE refines each buffered complex mixture chunk directly toward the target speech spectrum while carrying bounded causal context across chunks. To guard against speaker drift under streaming errors, it further adapts speaker conditioning dynamically from both past extracted speech and the corresponding mixture residual.

Our main contributions are threefold:
\begin{itemize}
    \item \textbf{Streaming flow-based TSE framework:} Formulates causal chunkwise TSE as continuous mixture-to-target rectified flow in the complex spectral domain, jointly refining all frames of each chunk with bounded acoustic histories.
    \item \textbf{Role-aware identity adaptation:} Refines the enrollment representation chunk by chunk using paired past outputs and mixture residuals, maintaining speaker consistency even when earlier chunks contain interference.
    \item \textbf{Two-stage streaming training:} Combines efficient rollout-free training on synthetically corrupted histories with predicted-history fine-tuning under waveform-level perceptual, fidelity, and speaker supervision.
\end{itemize}

We evaluate StreamFlowTSE on clean and noisy Libri2Mix~\cite{cosentino2020librimix} across chunk latencies from 64 to 1,024~ms, as well as on zero-shot out-of-domain VCTK2Mix. Across all matched chunk sizes and datasets, StreamFlowTSE consistently outperforms streaming baselines in waveform fidelity, perceptual quality, and recognition while maintaining strong intelligibility and speaker consistency. It also maintains low speaker confusion while running faster than real time. Controlled ablations further isolate the distinct contributions of continuous flow transport, bounded dual histories with synthetic corruption, role-aware identity adaptation, and Stage~2 waveform supervision.

%% file: sections/02_related_work.tex
\section{Related Work}
\label{sec:related_work}

\subsection{Discriminative Extraction}
Early neural TSE systems perform speaker-conditioned spectral masking, as in SpeakerBeam~\cite{zmolikova2019speakerbeam} and VoiceFilter~\cite{wang2019voicefilter}, or time-domain extraction in a learned latent space, as in SpEx~\cite{xu2020spex} and SpEx+~\cite{ge2020spexplus}. To meet real-time constraints, causal variants prioritize low algorithmic latency and compact computation: VoiceFilter-Lite~\cite{wang2020voicefilterlite} filters acoustic features for on-device ASR, Personalized PercepNet~\cite{giri2021personalizedpercepnet} targets low-complexity separation and enhancement, SpeakerBeam-SS~\cite{sato2024speakerbeamss} pairs lightweight convolutions with state-space modeling, and the causal band-split recurrent network in WeSep~\cite{zhang2026wesep} operates at single-window latency. Although discriminative models excel in efficiency and waveform alignment, their point-estimation objectives lack a clean-speech prior, limiting perceptual quality and talker stability under heavy overlap and noise.

\subsection{Generative Extraction}
Generative TSE addresses these perceptual limits by reconstructing target speech from ambiguous observations. Diffusion-based extractors operate in the complex spectral domain (DiffSpEx~\cite{nguyen2023diffspex}) or cascade latent diffusion with waveform decoding and a generative corrector (SoloSpeech~\cite{wang2025solospeech}), though utterance-level processing and multi-step sampling make them unsuitable for low-latency streaming. Codec language models instead predict discrete tokens. In offline settings, LauraTSE~\cite{tang2025lauratse} and GenTSE~\cite{li2026gentse} generate coarse tokens autoregressively before acoustic refinement, while hybrid systems pair a discriminative front end with a codec LM back end~\cite{zeng2026discriminativegenerative}. For streaming operation, StarTSE~\cite{peng2026startse} interleaves mixture chunks with target tokens while retaining decoder history and has been further tuned with WavLM-anchored preference optimization~\cite{peng2026dpotse}, and the concurrent Listen-Then-Resynthesize (LTR)~\cite{li2026ltr} resynthesizes target speech from chunkwise transcriptions and semantic features. Discrete token decoding, however, often degrades intelligibility and stability on short streaming chunks and noisy mixtures.

Flow matching~\cite{lipman2023flowmatching} and rectified flow~\cite{liu2023rectifiedflow} learn continuous velocity fields along direct transport paths without discrete tokenization. In offline TSE, FlowTSE~\cite{navon2025flowtse} generates mel spectrograms with a mixture-conditioned vocoder, while AD-FlowTSE~\cite{hsieh2026adflowtse} and MeanFlowTSE~\cite{shimizu2025meanflowtse} accelerate transport via mixing-ratio initialization and one-step average velocity, respectively. AlphaFlowTSE~\cite{li2026alphaflowtse} instead models finite-interval mixture-to-target transport and concatenates chunk spectra for long utterances. By contrast, StreamFlowTSE performs causal chunkwise rectified-flow TSE directly on the complex spectral grid, carrying bounded dual histories across chunks to maintain acoustic continuity.

\subsection{Speaker Conditioning}
Beyond static utterance-level speaker embeddings, several methods strengthen enrollment utilization via speaker--speech cross-attention~\cite{wang2021speakercrossattention}, frame-level enrollment attention without fixed embeddings (USEF-TSE~\cite{zeng2025useftse}), or waveform prefix prompting (LExt~\cite{shen2025lext}). Another line of work adapts speaker cues dynamically from past estimates: SpEx++~\cite{ge2021spexplusplus} and iterative refined adaptation~\cite{deng2021ira} reuse earlier outputs across passes, while EvoTSE~\cite{liu2026evotse} retrieves reliable estimates and anchored fast weights~\cite{ma2026afw} maintain an online speaker state across a stream. Relatedly, Xu et al.~\cite{xu2025positive_negative} contrast noisy enrollment segments where the target is known to be present or absent, and NECTAR~\cite{yoo2026nectar} derives an interferer-related negative clue from the mixture and the target enrollment through a centroid-space mapping of speaker embeddings. By contrast, StreamFlowTSE pairs past emitted speech with its mixture residual over the same causal window to update the enrollment embedding chunk by chunk based on estimated source roles.

\subsection{Auxiliary Losses}
Perceptual and feature-space losses are widely used in speech enhancement to align model outputs with human listening quality, including pretrained feature losses~\cite{germain2019deepfeature}, metric-driven discriminators such as MetricGAN~\cite{fu2019metricgan}, differentiable MOS predictors~\cite{rosenbaum2023mosregularization}, and multi-metric optimization~\cite{close2024multicmgan}. In rectified-flow TSE, however, velocity regression only supervises the flow field at individual time steps rather than the multi-step output waveform. Because Stage~2 of StreamFlowTSE already synthesizes multi-step waveforms during predicted-history fine-tuning, we naturally attach five waveform-level auxiliary losses targeting linguistic content, signal fidelity, speaker similarity, and perceptual quality, adding modest training cost and no inference overhead.

%% file: sections/03_method.tex
\section{Method}
\label{sec:method}

Let $x = s + i + w$ denote an incoming speech mixture composed of target speech $s$, interfering speech $i$, and background noise $w$, paired with an enrollment utterance $e$ from the target speaker. In streaming TSE, the mixture arrives as a continuous stream that is buffered and processed in sequential chunks. To reconstruct chunk $k$, StreamFlowTSE enforces a strict causal boundary: it conditions solely on the current mixture chunk, the static enrollment, and bounded histories of past mixture and extracted speech, without accessing future frames. Within each chunk, a rectified flow transports the observed complex mixture spectrum toward the clean target spectrum, and causal overlap-add synthesis emits the reconstructed waveform $\hat s$ incrementally on the input timeline.

\subsection{Overview}
\begin{figure*}[t]
    \centering
    \includegraphics[width=\textwidth]{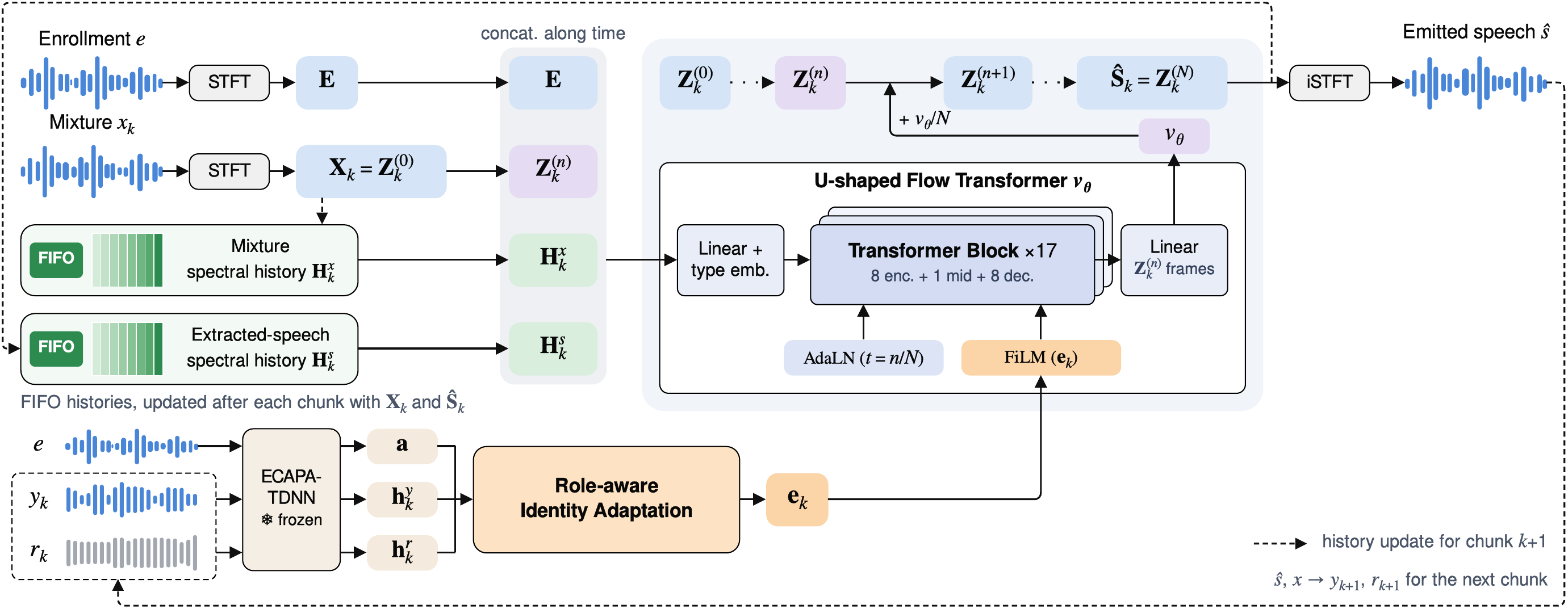}
    \caption{StreamFlowTSE pipeline for chunk $k$. The U-shaped velocity network $v_\theta$ refines $\mathbf Z_k^{(0)}=\mathbf X_k$ over $N$ Euler steps conditioned on $\mathbf E$, first-in, first-out (FIFO) histories $(\mathbf H_k^x, \mathbf H_k^s)$, and adapted embedding $\mathbf e_k$ from role-aware identity adaptation (Fig.~\ref{fig:role_conditioning}). Dashed arrows denote state hand-offs to chunk $k{+}1$.}
    \label{fig:stream_tse}
\end{figure*}

As illustrated in Fig.~\ref{fig:stream_tse}, StreamFlowTSE coordinates two coupled processing lanes at each chunk $k$: an \emph{acoustic extraction lane} (upper part) and a \emph{speaker identity conditioning branch} (lower part). In the acoustic lane, a right-aligned short-time Fourier transform (STFT) converts the arriving mixture chunk into its complex spectrum $\mathbf X_k$ (Section~\ref{sec:streaming_context}), initializing the chunkwise flow state at $\mathbf Z_k(0)=\mathbf X_k$. Over a fixed number of solver steps, a U-shaped Transformer velocity network (Section~\ref{sec:flow_extractor}) jointly refines all frames of $\mathbf Z_k(t)$ toward the target spectrum $\hat{\mathbf S}_k$, conditioned on the enrollment spectrum $\mathbf E$, the recent mixture and extracted-speech spectral histories ($\mathbf H_k^x$ and $\mathbf H_k^s$), and an adapted speaker embedding $\mathbf e_k$.

Once the chunkwise flow completes, causal inverse STFT reconstructs $\hat s$ via overlap-add, emitting samples as soon as all overlapping analysis windows have been processed and carrying the unresolved overlap tail into chunk $k{+}1$. Two bounded feedback routes then pass context to the next chunk: the spectral history buffers append $\mathbf X_k$ and $\hat{\mathbf S}_k$ to supply recent acoustic context and preserve continuity across chunk boundaries, while newly emitted target speech and time-aligned mixture samples feed the speaker identity conditioning branch. Rather than relying solely on the static enrollment embedding, this branch extracts complementary cues from the past emitted speech and its mixture residual to compute the adapted identity condition $\mathbf e_{k+1}$ for the next chunk via role-aware identity adaptation (Section~\ref{sec:role_correction}). The resulting embedding is held fixed across all solver steps of the chunk and injected into every Transformer block via feature-wise linear modulation (FiLM).

\subsection{Streaming Context}
\label{sec:streaming_context}
To eliminate analysis look-ahead beyond the current chunk, we apply a right-aligned STFT at 16~kHz with a 510-sample Hann window and a 128-sample (8-ms) hop. Because each analysis window ends at the most recently received sample, every frame becomes available immediately upon receiving its hop. Stacking the real and imaginary spectral components yields $512$ features per frame. We evaluate chunk sizes of 8, 16, 32, 64, and 128 frames, corresponding to 64, 128, 256, 512, and 1,024~ms, respectively. During synthesis, causal inverse STFT emits only samples whose overlapping frames are complete and flushes the final overlap tail at the end of the utterance.

Because a short chunk provides limited acoustic context on its own---particularly when a word or syllable spans a chunk boundary---we supply two bounded spectral histories, each retaining up to the most recent 128 frames (1.024~s). The mixture history $\mathbf H_k^x$ preserves the full observed acoustic scene prior to chunk $k$, retaining target energy even if an earlier chunk attenuated or missed it. Conversely, the extracted-speech history $\mathbf H_k^s$ stores the model's preceding target estimates, preserving the speaker trajectory and local spectral continuity across boundaries. After chunk $k$ is solved, we append $\mathbf X_k$ and $\hat{\mathbf S}_k$ to $\mathbf H_k^x$ and $\mathbf H_k^s$ and discard frames older than 128 hops.

\subsection{Chunkwise Flow}
\label{sec:flow_extractor}
Let $\mathbf S_k \in \mathbb R^{512\times M_k}$ denote the clean target spectrum aligned with the $M_k$-frame mixture spectrum $\mathbf X_k \in \mathbb R^{512\times M_k}$. Operating directly on the complex STFT grid and initializing the flow at the observed mixture rather than noise anchors the trajectory to the input time--frequency structure. Following rectified flow~\cite{liu2023rectifiedflow}, we define a linear transport path between the mixture and target spectra over flow time $t \in [0,1]$,
\begin{equation}
    \mathbf Z_k(t)=(1-t)\mathbf X_k+t\mathbf S_k,
    \qquad t\in[0,1],
    \label{eq:flow_path}
\end{equation}
whose constant target velocity is $\mathbf S_k - \mathbf X_k$. A velocity network $v_\theta$ with trainable parameters $\theta$ predicts this drift given the conditioning set $\mathcal C_k = (\mathbf E, \mathbf H_k^s, \mathbf H_k^x, \mathbf e_k)$.

We parameterize $v_\theta$ as a U-shaped Transformer comprising eight encoder blocks, one middle block, and eight decoder blocks connected by symmetric skip connections, with hidden width $1024$ and $16$ attention heads. The three spectral conditions and the current flow state $\mathbf Z_k(t)$ are projected through a shared linear layer to the hidden dimension, tagged with learned stream-type embeddings to identify their origin, and concatenated into a single token sequence. Self-attention with shared rotary positional embeddings (RoPE) across this sequence lets frames in chunk $k$ attend to neighboring frames within the chunk as well as enrollment and historical acoustic cues, while the output projection predicts velocities exclusively for the $M_k$ current-chunk frames. Flow time $t$ modulates each block through adaptive layer normalization (AdaLN)~\cite{peebles2023dit}, whereas the adapted speaker embedding $\mathbf e_k$ (Section~\ref{sec:role_correction}) modulates every block via FiLM~\cite{perez2018film}: a shared projector followed by a block-specific affine head maps $\mathbf e_k$ to a channelwise scale offset $\boldsymbol\gamma_\ell(\mathbf e_k)$ and bias $\boldsymbol\xi_\ell(\mathbf e_k)$ for block $\ell$, transforming block features by scaling each channel with $1+\boldsymbol\gamma_\ell(\mathbf e_k)$ and adding $\boldsymbol\xi_\ell(\mathbf e_k)$.

\subsubsection{Inference}
\label{sec:streaming_inference}
At inference, the enrollment spectrum $\mathbf E$ and enrollment embedding $\mathbf a$ are precomputed once before streaming begins, and the adapted identity condition $\mathbf e_k$ is computed once per chunk and cached across solver steps. Starting from $\mathbf Z_k^{(0)} = \mathbf X_k$, we integrate the learned velocity field with $N$ uniform Euler steps ($N = 8$ by default, giving $\mathrm{NFE}=N$ network evaluations per chunk) for $n=0,\ldots,N-1$:
\begin{equation}
    \mathbf Z_k^{(n+1)}=\mathbf Z_k^{(n)}+
      \frac{1}{N}v_\theta\!\left(\mathbf Z_k^{(n)},\frac{n}{N};\mathcal C_k\right).
    \label{eq:euler}
\end{equation}
The terminal state $\hat{\mathbf S}_k = \mathbf Z_k^{(N)}$ serves as the estimated target spectrum for chunk $k$. A fixed step count $N$ bounds per-chunk computation, while updating all $M_k$ frames on the mixture's spectral grid with causal overlap-add preserves the exact input length.

\subsection{Role-Aware Identity Adaptation}
\label{sec:role_correction}
\begin{figure}[t]
    \centering
    \includegraphics[width=0.96\columnwidth]{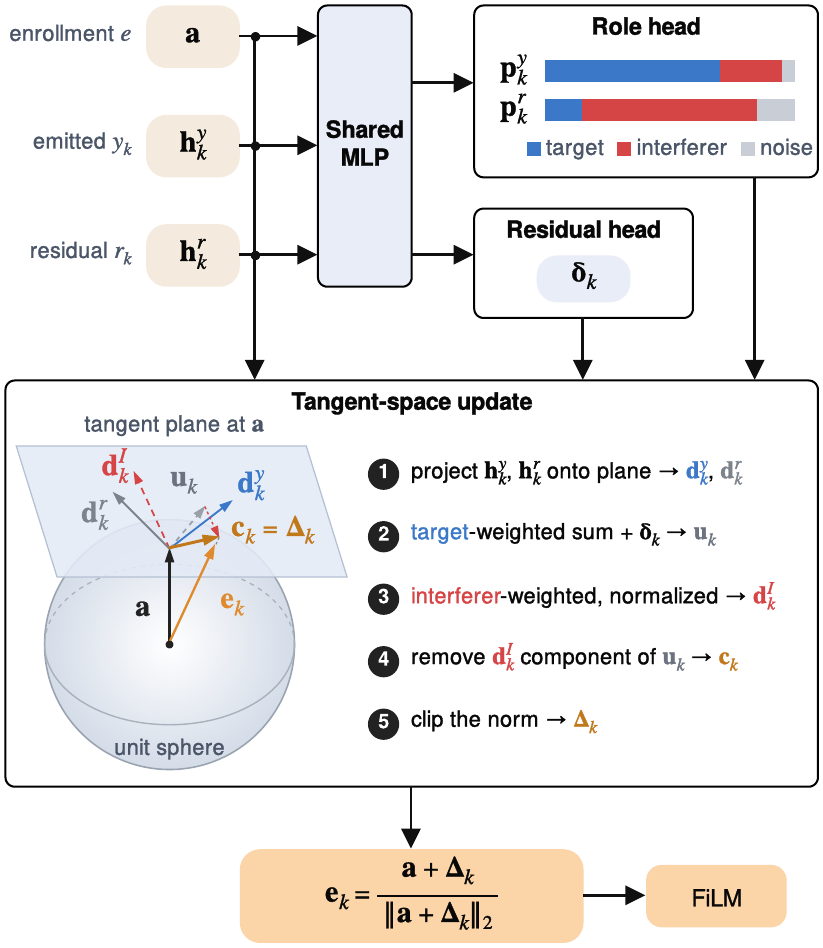}
    \caption{Role-aware identity adaptation for chunk $k$. A shared MLP maps $(\mathbf a, \mathbf h_k^y, \mathbf h_k^r)$ to role probabilities $(\mathbf p_k^y, \mathbf p_k^r)$ and a learned residual $\boldsymbol\delta_k$, driving a bounded tangent-space update $\boldsymbol\Delta_k$ to produce $\mathbf e_k$ for FiLM. Probabilities and vectors are illustrative.}
    \label{fig:role_conditioning}
\end{figure}

Although the enrollment utterance $e$ specifies whom to extract, channel mismatch, speaking-rate shifts, or vocal variations between $e$ and the ongoing conversation can weaken static speaker conditioning. Recent speech from the same stream provides an in-session cue, yet past extractions may contain residual noise or interference while the mixture residual retains unextracted signal components. StreamFlowTSE therefore pairs the past emitted speech with its mixture residual: role-aware identity adaptation (Fig.~\ref{fig:role_conditioning}) estimates the target, interference, and noise proportions of both waveforms and uses them to adjust the enrollment anchor chunk by chunk.

\subsubsection{History Embeddings}
\label{sec:historical_evidence}
Prior to processing chunk $k$, we take up to 1.024~s of the most recent safely emitted target speech and the time-aligned mixture over the identical causal interval $\mathcal I_k$, forming the complementary waveform pair
\begin{equation}
    y_k=\hat{s}_{\mathcal I_k},\qquad r_k=x_{\mathcal I_k}-y_k.
    \label{eq:complementary_waveforms}
\end{equation}
Restricting $\mathcal I_k$ to already emitted samples ensures that no unresolved overlap-add frames enter the identity branch. A shared, frozen SpeechBrain ECAPA-TDNN~\cite{desplanques2020ecapa} encoder maps the enrollment $e$ to a unit-normalized 192-dimensional anchor $\mathbf a$, and encodes $y_k$ and $r_k$ into unit-normalized embeddings $\mathbf h_k^y$ and $\mathbf h_k^r$, respectively.

\subsubsection{Role and Residual Heads}
To assess how reliably each historical waveform reflects the enrolled speaker, a compact multilayer perceptron (MLP) receives the concatenation $[\mathbf a; \mathbf h_k^y; \mathbf h_k^r; \mathbf a^\top\mathbf h_k^y; \mathbf a^\top\mathbf h_k^r] \in \mathbb R^{578}$, combining the three unit vectors with their explicit cosine agreements against the anchor. Two shared 256-unit hidden layers with SiLU activations feed two parallel linear heads: a \emph{role head} that predicts three-class probability distributions $\mathbf p_k^y$ and $\mathbf p_k^r$ over target speech ($T$), interfering speech ($I$), and background noise ($N$) independently for $y_k$ and $r_k$, and a \emph{residual head} that predicts a 192-dimensional learned residual $\boldsymbol\delta_k$ to capture fine-grained identity refinements beyond the span of $\mathbf h_k^y$ and $\mathbf h_k^r$.

\subsubsection{Identity Update}
To avoid rescaling or overwriting the unit-norm anchor $\mathbf a$, we project every update component onto the tangent space at $\mathbf a$ via $\mathcal P_{\mathbf a}(\mathbf v) = \mathbf v - (\mathbf a^\top\mathbf v)\mathbf a$. Writing $\mathbf d_k^y = \mathcal P_{\mathbf a}(\mathbf h_k^y)$ and $\mathbf d_k^r = \mathcal P_{\mathbf a}(\mathbf h_k^r)$, we combine the target-weighted history directions with the projected learned residual to form the raw update
\begin{equation}
    \mathbf u_k=p_{k,T}^y\mathbf d_k^y
        +p_{k,T}^r\mathbf d_k^r
        +\eta\mathcal P_{\mathbf a}(\boldsymbol\delta_k),
    \label{eq:target_direction}
\end{equation}
where $p_{k,T}^y$ and $p_{k,T}^r$ denote the predicted target-role probabilities for $y_k$ and $r_k$, and $\eta = 0.1$ scales the near-zero-initialized learned residual before overall norm clipping bounds the final update magnitude.

Next, we remove the component aligned with the estimated interference direction. Using the predicted interference probabilities $p_{k,I}^y$ and $p_{k,I}^r$, we form the weighted interference direction $p_{k,I}^y\mathbf d_k^y + p_{k,I}^r\mathbf d_k^r$ and normalize it to a unit vector $\mathbf d_k^I$ (or $\mathbf 0$ when the sum vanishes). Subtracting only the component of $\mathbf u_k$ positively aligned with $\mathbf d_k^I$ gives
\begin{equation}
    \mathbf c_k=\mathcal P_{\mathbf a}\!\left(
       \mathbf u_k-\beta_k[\mathbf u_k^\top\mathbf d_k^I]_+\mathbf d_k^I
    \right),
    \label{eq:interference_projection}
\end{equation}
where $[z]_+ = \max\{z,0\}$ prevents anti-aligned components from being attenuated, and $\beta_k = \min\{1, p_{k,I}^y + p_{k,I}^r\}$ caps the subtraction factor at unity so projection never overshoots into a sign reversal.

Finally, to keep each chunkwise adjustment bounded relative to the enrollment anchor, we clip the Euclidean norm of $\mathbf c_k$ to at most $1$ to obtain the identity update $\boldsymbol\Delta_k$, apply it to the enrollment anchor, and re-normalize onto the unit hypersphere:
\begin{equation}
    \mathbf e_k=\frac{\mathbf a+\boldsymbol\Delta_k}
        {\|\mathbf a+\boldsymbol\Delta_k\|_2}.
    \label{eq:corrected_condition}
\end{equation}
Because $\boldsymbol\Delta_k$ is orthogonal to $\mathbf a$ and $\|\boldsymbol\Delta_k\|_2\le 1$, the adapted condition $\mathbf e_k$ deviates from the anchor by at most $45^\circ$.
When the accumulated emitted history is shorter than 0.5~s (for example, at stream onset) or both historical waveforms fall below the silence threshold ($10^{-5}$~RMS), the module bypasses adaptation and reverts directly to the enrollment anchor, $\mathbf e_k = \mathbf a$.

%% file: sections/04_training.tex
\section{Training}
\label{sec:training}
At inference, StreamFlowTSE feeds its earlier extractions back as spectral and waveform histories for subsequent chunks. Rolling out the multi-step solver over all preceding chunks from random initialization would be computationally prohibitive and noisy while the extractor is still uncalibrated. We therefore decouple representation learning from closed-loop feedback adaptation through a two-stage training protocol.

In \emph{Stage~1}, we construct the extracted-speech history from ground-truth target speech and, on half of the training examples, inject structured synthetic corruptions---interference leakage, transient target attenuation, or speaker substitution---into the past interval. This avoids multi-step rollouts while exposing the model to realistic extraction errors and supplying exact energy-based targets for the role head. In \emph{Stage~2}, we close the train--inference exposure gap by rolling out preceding chunks with the current streaming solver to produce genuine predicted histories. Because single-point velocity matching does not directly supervise the multi-step synthesized waveform, we also run the streaming solver over a bounded chunk window on selected training examples and apply five auxiliary losses to the emitted speech, jointly optimizing linguistic content, waveform fidelity, speaker consistency, and perceptual quality.

\subsection{Flow Objective}
\label{sec:flow_objective}
For each training example $b$, we sample a flow time $t_b \sim \mathcal U(0,1)$ and form the linear interpolation $\mathbf Z_b(t_b) = (1-t_b)\mathbf X_b + t_b\mathbf S_b$ between the current-chunk mixture spectrum $\mathbf X_b$ and clean target spectrum $\mathbf S_b$. Given the conditioning tuple $\mathcal C_b = (\mathbf E_b, \mathbf H_b^s, \mathbf H_b^x, \mathbf e_b)$ defined in Section~\ref{sec:flow_extractor}, we compute the mean squared velocity error averaged uniformly over spectral dimensions $d$ and valid frames $m$ of the current chunk:
\begin{equation}
\begin{split}
    \ell_b=\mathbb E_{d,m}\!\Big[\big(&v_\theta(\mathbf Z_b(t_b),t_b;\mathcal C_b)_{d,m}\\
        &-(\mathbf S_b-\mathbf X_b)_{d,m}\big)^2\Big].
\end{split}
    \label{eq:velocity_error}
\end{equation}
Following MeanFlowTSE~\cite{shimizu2025meanflowtse}, we stabilize velocity regression across varying flow times and mixture energies with stop-gradient adaptive weighting,
\begin{equation}
    \mathcal L_{\mathrm{RF}}=\mathbb E_b\!\left[
        \ell_b\,\operatorname{sg}\!\left((\ell_b+10^{-3})^{-1}\right)
    \right],
    \label{eq:rf_loss}
\end{equation}
where $\mathbb E_b$ denotes the batch average, $\operatorname{sg}(\cdot)$ blocks gradients through the inverse weight, and $10^{-3}$ lower-bounds the denominator.

\subsection{Stage 1 Training}
\label{sec:training_corruption}

\subsubsection{History Construction}
For each training example, we draw an aligned three-second crop of the mixture $x$, target speech $s$, and interfering speech $i$, with background noise given by $w = x - s - i$, and crop the enrollment utterance $e$ independently. We randomly select a target chunk within the three-second crop and derive all spectral and waveform histories strictly from the audio preceding that chunk.

To construct the simulated past extraction $y$ (whose complex spectrum forms $\mathbf H_k^s$ and whose mixture residual is $r = x - y$), we retain the clean target history ($y = s$) with probability $0.5$. With the remaining probability $0.5$, we corrupt the eligible past interval preceding the target chunk using one of three error modes sampled with probabilities $0.45$, $0.45$, and $0.10$, respectively:
\begin{itemize}
    \item \emph{Leakage} simulates incomplete suppression of competing sources by setting $y = s + g(i + w)$ with random gain $g \sim \mathcal U(0, 0.5)$.
    \item \emph{Local target attenuation} simulates temporary target dropout by attenuating $y = g s$ ($g \sim \mathcal U(0, 0.3)$) over a random contiguous segment spanning 10--40\% of the past window while keeping $y = s$ elsewhere.
    \item \emph{Speaker substitution} simulates speaker confusion by setting $y = i$, exposing both the flow backbone and the identity branch to wrong-talker histories.
\end{itemize}

\subsubsection{Identity Supervision}
\label{sec:identity_supervision}
Because every synthetic history $y$ and its residual $r = x - y$ are linear combinations of known components, their exact target, interference, and noise energies $(E_T, E_I, E_N)$ over the causal waveform interval $\mathcal I_k$ (Section~\ref{sec:historical_evidence}) are known in closed form. Normalizing these mean-square energies yields the soft role label
\begin{equation}
    \mathbf q=\frac{(E_T,E_I,E_N)}{E_T+E_I+E_N}
    \label{eq:soft_role_label}
\end{equation}
for each stream.

\begin{subequations}
\label{eq:identity_losses}
Let $\mathbf p$ denote the role head's predicted probability vector aligned with $\mathbf q$. We supervise role prediction via confidence-weighted cross-entropy with weight $\omega = \max(\mathbf q)$:
\begin{equation}
    \mathcal L_{\mathrm{role}}
    =-\frac{\mathbb E_{\mathrm{hist}}[\omega\,\mathbf q^\top\log\mathbf p]}
            {\mathbb E_{\mathrm{hist}}[\omega]},
    \label{eq:role_loss}
\end{equation}
where the logarithm operates elementwise and $\mathbb E_{\mathrm{hist}}$ averages across both streams over examples with usable history. Weighting by $\omega$ places stronger emphasis on intervals dominated by a single role rather than ambiguous mixtures.

To guide the adapted embedding $\mathbf e_b$ toward the target speaker's in-session acoustics, we encode the clean target speech over the same interval $\mathcal I_k$ to obtain a reference embedding $\mathbf e_b^\star$ and minimize its cosine distance to $\mathbf e_b$. Simultaneously, a shift penalty regularizes the magnitude of the identity update $\boldsymbol\Delta_b$ relative to the enrollment anchor:
\begin{align}
    \mathcal L_{\mathrm{rec}}
        &=\mathbb E_{\mathrm{valid}}\!\left[1-\mathbf e_b^\top\mathbf e_b^\star\right],
        \label{eq:rec_loss}\\
    \mathcal L_{\mathrm{shift}}
        &=\mathbb E_b\!\left[\|\boldsymbol\Delta_b\|_2^2\right],
        \label{eq:shift_loss}
\end{align}
\end{subequations}
where $\mathbb E_{\mathrm{valid}}$ averages over examples for which both $\mathbf e_b$ and $\mathbf e_b^\star$ have valid history.

Combining velocity matching with identity supervision yields the Stage~1 objective:
\begin{equation}
\begin{split}
    \mathcal L_{\mathrm{stage\,1}}={}&\mathcal L_{\mathrm{RF}}
        +0.05\bigl(\mathcal L_{\mathrm{rec}}+\mathcal L_{\mathrm{role}}\bigr)\\
        &+0.001\mathcal L_{\mathrm{shift}}.
\end{split}
\label{eq:stage_one_loss}
\end{equation}

\subsection{Stage 2 Fine-Tuning}
\label{sec:online_training}

\subsubsection{Predicted Histories}
Stage~2 initializes from the matched Stage~1 checkpoint trained on the same mixture condition (clean or noisy) and chunk size. For each sampled target chunk $k$, we sequentially process all preceding chunks in the training crop using the current model and the $N$-step Euler solver of Section~\ref{sec:flow_extractor}. The resulting estimated spectra populate $\mathbf H_k^s$, while the causally emitted speech $y_k$ and aligned mixture residual $r_k$ over $\mathcal I_k$ (Section~\ref{sec:historical_evidence}) drive role-aware identity adaptation. We detach these predicted histories before evaluating gradients on chunk $k$, aligning the feedback distribution with streaming inference without backpropagating through the entire prefix.

Stage~2 preserves $\mathcal L_{\mathrm{RF}}$, $\mathcal L_{\mathrm{rec}}$, and $\mathcal L_{\mathrm{shift}}$. We drop $\mathcal L_{\mathrm{role}}$ because exact source-component decompositions of model-generated histories are no longer defined.

\subsubsection{Auxiliary Losses}
\label{sec:auxiliary_losses}
While $\mathcal L_{\mathrm{RF}}$ supervises instantaneous velocity at a single randomly drawn flow time $t_b$, downstream extraction quality depends on the cumulative $N$-step trajectory and causal overlap-add synthesis. To supervise the generated speech directly, we sample a contiguous chunk window (2.048~s nominal duration, spanning 32, 16, 8, 4, or 2 chunks for chunk sizes of 64, 128, 256, 512, or 1,024~ms) within selected three-second training crops. Any chunks preceding this window are rolled out without gradients to populate realistic histories; within the window, we execute the streaming solver and differentiable overlap-add synthesis to produce the emitted segment $\hat s$ aligned with clean target $s$. Gradients backpropagate through all $N$ Euler steps and waveform synthesis within each chunk, while histories passed between chunks remain detached to keep memory bounded.

Let $\mathbb E_{\mathrm{aux}}$ denote the average over the selected examples eligible for each term. We apply five complementary waveform-level losses:
\begin{subequations}
\label{eq:auxiliary_losses}
First, to preserve phonetic and linguistic content, the \emph{content loss} matches unit-normalized representations $\boldsymbol\phi_m(\cdot)$ extracted from layer~9 of frozen HuBERT Base~\cite{hsu2021hubert} across aligned frames $m$:
\begin{equation}
    \mathcal L_{\mathrm H}=\mathbb E_{\mathrm{aux}}\!\left[
        \mathbb E_m\left[\|\boldsymbol\phi_m(\hat s)-\boldsymbol\phi_m(s)\|_2^2\right]
    \right].
    \label{eq:hubert_loss}
\end{equation}

Second, to enforce sample-accurate waveform fidelity, the \emph{reconstruction loss} minimizes negative SI-SDR~\cite{leroux2019sdr} over non-silent targets. Letting $\hat s_0$ and $s_0$ denote the zero-mean estimate and target and $s_{\parallel} = (\langle\hat s_0, s_0\rangle / \|s_0\|_2^2)s_0$ the target projection, we define
\begin{equation}
    \mathcal L_{\mathrm S}=-\mathbb E_{\mathrm{aux}}\!\left[
        10\log_{10}\frac{\|s_{\parallel}\|_2^2}{\|\hat s_0-s_{\parallel}\|_2^2}
    \right].
    \label{eq:sisdr_loss}
\end{equation}

Third, to reinforce target speaker consistency on the synthesized speech, the \emph{speaker-similarity loss} minimizes the cosine distance between unit-normalized embeddings $\boldsymbol\psi(\hat s)$ and $\boldsymbol\psi(s)$ extracted by a frozen WeSpeaker ECAPA-TDNN512-LM\footnote{\url{https://huggingface.co/Wespeaker/wespeaker-ecapa-tdnn512-LM}}~\cite{wang2023wespeaker} encoder:
\begin{equation}
    \mathcal L_{\mathrm{spk}}=\mathbb E_{\mathrm{aux}}\!\left[
        1-\boldsymbol\psi(\hat s)^\top\boldsymbol\psi(s)
    \right].
    \label{eq:speaker_similarity_loss}
\end{equation}

Fourth and fifth, to suppress residual artifacts and improve naturalness, two reference-free \emph{quality losses} maximize the calibrated overall quality score $Q_{\mathrm O}$ from DNSMOS P.835~\cite{reddy2022dnsmos835} and the MOS estimate $Q_{\mathrm P}$ from DNSMOS P.808~\cite{reddy2021dnsmos}:
\begin{align}
    \mathcal L_{\mathrm O}&=-\mathbb E_{\mathrm{aux}}[Q_{\mathrm O}(\hat s)],
    \label{eq:dnsmos_loss}\\
    \mathcal L_{\mathrm P}&=-\mathbb E_{\mathrm{aux}}[Q_{\mathrm P}(\hat s)].
    \label{eq:p808_loss}
\end{align}
\end{subequations}
The four pretrained networks behind these losses (HuBERT, WeSpeaker, and the two DNSMOS predictors) remain frozen; together with the analytic SI-SDR term, all five losses pass gradients directly to the generated waveform $\hat s$ without adding any inference-time parameters.

\subsubsection{Stage 2 Objective}
\label{sec:joint_objective}
The complete Stage~2 objective combines flow matching, identity regularization, and all five auxiliary losses:
\begin{equation}
\begin{split}
    \mathcal L_{\mathrm{stage\,2}}={}&\mathcal L_{\mathrm{RF}}
        +\lambda_{\mathrm{rec}}\mathcal L_{\mathrm{rec}}
        +\lambda_{\mathrm{shift}}\mathcal L_{\mathrm{shift}}\\
       &+\lambda_{\mathrm H}\mathcal L_{\mathrm H}
        +\lambda_{\mathrm S}\mathcal L_{\mathrm S}
        +\lambda_{\mathrm{spk}}\mathcal L_{\mathrm{spk}}\\
       &+\lambda_{\mathrm O}\mathcal L_{\mathrm O}
        +\lambda_{\mathrm P}\mathcal L_{\mathrm P}.
\end{split}
\label{eq:stage_two_loss}
\end{equation}
We set $\lambda_{\mathrm{rec}}=0.05$, $\lambda_{\mathrm H}=\lambda_{\mathrm S}=\lambda_{\mathrm{spk}}=0.01$, and $\lambda_{\mathrm{shift}}=\lambda_{\mathrm O}=\lambda_{\mathrm P}=0.001$. While $\mathcal L_{\mathrm{RF}}$, $\mathcal L_{\mathrm{rec}}$, and $\mathcal L_{\mathrm{shift}}$ are computed across the full effective batch of 128 examples, we evaluate the auxiliary rollout losses on eight randomly selected examples per optimizer update ($1/16$ of the batch), keeping Stage~2 memory and computation tractable.

%% file: sections/05_experiments.tex
\section{Experiments}
\label{sec:experiments}

\subsection{Datasets}
\label{sec:data_protocol}
\noindent\textbf{Libri2Mix.} We conduct in-domain training and evaluation on 16-kHz Libri2Mix~\cite{cosentino2020librimix}. Clean mixtures combine two utterances from distinct LibriSpeech~\cite{panayotov2015librispeech} speakers, while noisy mixtures incorporate background noise from WHAM!~\cite{wichern2019wham}. Following prior flow-based~\cite{navon2025flowtse,shimizu2025meanflowtse} and codec LM~\cite{tang2025lauratse} TSE evaluations, we adopt the standard fully overlapped MIN configuration, where mixture length is determined by the shorter utterance.

Separate clean and noisy models are trained on 64,700 mixtures (train-100 and train-360) and evaluated on 3,000 test mixtures per condition (using a fixed 20\% subset of the 3,000 development mixtures for validation). Evaluating both speakers per test mixture yields 6,000 target trials, each paired with a distinct enrollment utterance.

\noindent\textbf{VCTK2Mix.} To assess out-of-domain generalization across unseen speakers and noise environments, we construct a 16-kHz test benchmark by mixing two VCTK speakers~\cite{veaux2013voicebank} under the same MIN duration rule, with background noise drawn equally from DEMAND~\cite{thiemann2013demand} and CHiME-3~\cite{barker2015chime3,barker2026chime3noise}. Target-to-interferer level ratios and combined-speech-to-noise SNRs are drawn uniformly from $[-5, 5]$~dB and $[0, 15]$~dB, respectively. The resulting test set comprises 2,000 mixtures totaling 1.56~h from 107 speakers, with the complete shorter utterance designated as the target and paired with a separate enrollment utterance. Models are evaluated without adaptation to this test set.

\subsection{Training and Inference}
\label{sec:training_inference}
Following Sections~\ref{sec:method} and~\ref{sec:training}, we evaluate chunk sizes of 64, 128, 256, 512, and 1,024~ms, using eight Euler steps by default and two Euler steps for the 64-ms configuration. During training, mixtures and enrollments are independently cropped to 3~s. Both stages use BF16 mixed precision, an effective batch size of 128, AdamW with weight decay $0.01$, and gradient-norm clipping at $0.5$.

In Stage~1, each configuration trains for 2,000 epochs on four RTX~5090 GPUs (about nine days); the learning rate warms up linearly to $10^{-4}$ over 5 epochs and decays to $10^{-5}$ along a cosine schedule, with model selection performed on the development split. In Stage~2, we initialize from the matching Stage~1 checkpoint and fine-tune for 50 epochs, warming up the learning rate to $5\times10^{-6}$ over 2 epochs before cosine decay to $10^{-6}$. Because each training chunk requires a sequential multi-step rollout over preceding chunks, Stage~2 costs far more per epoch than Stage~1 and becomes increasingly expensive at shorter chunk sizes with more rollout chunks (taking about 3.5 days for 50 epochs on eight RTX~5090 GPUs at 512~ms); for this reason, the 64-ms configuration uses two Euler steps in Stage~2 and at inference.

\subsection{Evaluation Metrics}

\subsubsection{Reference-Based}
We measure waveform reconstruction, perceptual quality, and speech intelligibility against the clean target using scale-invariant signal-to-distortion ratio (SI-SDR, in dB)~\cite{leroux2019sdr}, wideband perceptual evaluation of speech quality (PESQ)~\cite{itu2005pesqwb}, and extended short-time objective intelligibility (ESTOI)~\cite{jensen2016estoi}. In the main result tables, SI-SDR is omitted for codec-based language models because subtle timing and phase shifts introduced by neural waveform decoding heavily penalize sample-aligned distortion metrics; complete SI-SDR values for those systems are provided in the supplementary material.

Speaker similarity (SIM) is measured as the cosine similarity between embeddings of the estimated speech and clean target computed by two independent pretrained encoders: WavLM-Base+-SV\footnote{\url{https://huggingface.co/microsoft/wavlm-base-plus-sv}}~\cite{chen2022wavlm}, reported as raw cosine similarity, and WeSpeaker ResNet221-LM\footnote{\url{https://huggingface.co/Wespeaker/wespeaker-voxceleb-resnet221-LM}}~\cite{wang2023wespeaker}, rescaled from cosine $c$ to $[0,1]$ via $(1+c)/2$.

For speech recognition, because MIN truncation can clip the longer utterance relative to its transcript, we evaluate strictly against original corpus transcripts rather than ASR-derived differential WER~\cite{tang2025lauratse}. We transcribe extracted outputs with frozen Qwen3-ASR-1.7B\footnote{\url{https://huggingface.co/Qwen/Qwen3-ASR-1.7B}}~\cite{shi2026qwen3asr} and report corpus-level word error rate (WER) over the 3,004 Libri2Mix test trials whose complete target utterances survive truncation (2,996 shorter utterances plus both speakers in 4 equal-length mixtures), and over all 2,000 VCTK2Mix targets.

\input{tables/main_noisy_results}

\subsubsection{Reference-Free}
To evaluate perceptual naturalness and background cleanliness directly from the extracted waveform without clean references, we report three non-intrusive quality predictors: DNSMOS P.835 overall quality (OVRL, reported as DNSMOS)~\cite{reddy2022dnsmos835}, DNSMOS P.808 MOS~\cite{reddy2021dnsmos}, and NISQA v2.0 overall MOS~\cite{mittag2021nisqa}. Because DNSMOS P.835 and P.808 also serve as Stage~2 objectives (following metric-driven enhancement~\cite{fu2019metricgan}), we treat the never-optimized NISQA alongside PESQ and ESTOI as primary perceptual indicators.

\subsection{Baselines}
We compare StreamFlowTSE against representative publicly available discriminative and generative systems spanning offline and streaming operation:

\subsubsection{Discriminative}\leavevmode\par\nobreak
\noindent\textbf{WeSep}~\cite{zhang2026wesep} performs complex spectral masking with a band-split recurrent network. We retrain both offline and causal TF-Map + Context variants on clean and noisy Libri2Mix with a frozen pretrained speaker encoder. Causal WeSep operates at 32-ms algorithmic latency with a compact 27.2-M / 33.1-GMAC/s footprint, serving as a lightweight low-latency discriminative reference.

\smallskip
\subsubsection{Generative (LM-based)}\leavevmode\par\nobreak
\noindent\textbf{UniSE}~\cite{yan2026unise} generates target speech tokens via a decoder-only language model; we evaluate the authors' released checkpoint offline.

\noindent\textbf{LLaSE-G1}~\cite{kang2025llase} maps continuous WavLM representations to X-Codec2 tokens in a single non-autoregressive pass; we evaluate its released checkpoint offline.

\noindent\textbf{Metis-TSE}~\cite{wang2025metis} synthesizes target speech through iterative masked token prediction; we evaluate the released rank-32 LoRA TSE checkpoint offline.

\noindent\textbf{LauraTSE}~\cite{tang2025lauratse} autoregressively predicts coarse codec tokens followed by acoustic refinement. For clean mixtures, we use the released checkpoint trained on dynamically mixed clean LibriSpeech and fine-tuned on clean Libri2Mix. For noisy mixtures, we train a matched model following the same two-stage recipe, adding WHAM!~\cite{wichern2019wham} noise at 0--15~dB SNR in the first stage and fine-tuning on noisy Libri2Mix in the second. Both models are evaluated offline and in LauraTSE's native prefix-incremental streaming mode across matched hops, carrying prior coarse tokens until EOS and emitting empty output if EOS triggers immediately.

\smallskip
\subsubsection{Generative (Flow Matching / Diffusion)}\leavevmode\par\nobreak
\noindent\textbf{SoloSpeech}~\cite{wang2025solospeech} cascades latent diffusion extraction with waveform decoding and a generative corrector. We evaluate the released checkpoint offline using 200 DDIM steps, four-candidate speaker reranking, and the waveform corrector.

\noindent\textbf{MeanFlowTSE}~\cite{shimizu2025meanflowtse} is a strong single-step flow-based TSE system. We evaluate its released 3-s checkpoints as an offline reference, and adapt it into a streaming baseline via a causal 3-s sliding window: at each hop, both the mixture-ratio predictor and the separator process the trailing 3-s mixture window (left zero-padded at onset) and emit only the new hop. The supplementary material also evaluates an alternative chunk-retrained adaptation without history, alongside clean Libri2Mix comparisons with StarTSE~\cite{peng2026startse} (published) and concurrent LTR~\cite{li2026ltr} (released checkpoint).

%% file: tables/main_noisy_results.tex
\begin{table*}[!t]
\centering
\caption{Target speaker extraction on noisy Libri2Mix. Best offline and matched-chunk streaming scores are bolded separately. $^{\ddagger}$Uses two Euler steps, as discussed in Section~\ref{sec:training_inference}.}
\label{tab:main_noisy_results}
\footnotesize
\renewcommand{\arraystretch}{0.98}
\setlength{\tabcolsep}{3pt}
\begin{tabular*}{\textwidth}{@{\extracolsep{\fill}}lccccccccc@{}}
\hline
System & Chunk & PESQ $\uparrow$ & ESTOI $\uparrow$ & SI-SDR $\uparrow$ & DNSMOS $\uparrow$ & \begin{tabular}[c]{@{}c@{}}P.808\\MOS $\uparrow$\end{tabular} & NISQA $\uparrow$ & WER $\downarrow$ & \begin{tabular}[c]{@{}c@{}}WavLM / WeSpk\\SIM $\uparrow$\end{tabular} \\
\hline
\multicolumn{10}{@{}c@{}}{\setlength{\fboxsep}{0pt}\makebox[0pt][c]{\colorbox[gray]{0.92}{\makebox[\textwidth][c]{\rule[-0.45ex]{0pt}{2.9ex}\textbf{Discriminative}}}}} \\[1pt]
\textbf{WeSep} & Offline & 2.06 & 0.78 & 11.84 & 3.05 & 3.62 & 3.76 & \textbf{6.75\%} & 0.959 / 0.859 \\
 & Causal & 1.65 & 0.70 & 9.11 & 2.67 & 3.37 & 3.35 & 11.19\% & 0.950 / 0.833 \\
\hline
\multicolumn{10}{@{}c@{}}{\setlength{\fboxsep}{0pt}\makebox[0pt][c]{\colorbox[gray]{0.92}{\makebox[\textwidth][c]{\rule[-0.45ex]{0pt}{2.9ex}\textbf{Generative (LM-based)}}}}} \\[1pt]
\textbf{UniSE} & Offline & 1.38 & 0.61 & -- & \textbf{3.35} & 3.76 & 4.02 & 43.28\% & 0.928 / 0.748 \\
\noalign{\vskip 1pt{\color[gray]{0.55}\hrule height 0.3pt}\vskip 1pt}
\textbf{LLaSE-G1} & Offline & 1.19 & 0.46 & -- & 3.14 & 3.59 & 3.82 & 60.88\% & 0.887 / 0.683 \\
\noalign{\vskip 1pt{\color[gray]{0.55}\hrule height 0.3pt}\vskip 1pt}
\textbf{Metis-TSE} & Offline & 1.17 & 0.55 & -- & 3.19 & 3.59 & 4.11 & 33.60\% & 0.945 / 0.792 \\
\noalign{\vskip 1pt{\color[gray]{0.55}\hrule height 0.3pt}\vskip 1pt}
\textbf{LauraTSE} & Offline & 1.74 & 0.72 & -- & 3.34 & \textbf{3.78} & 4.23 & 20.62\% & 0.953 / 0.815 \\
 & 1024 ms & 1.44 & 0.64 & -- & 3.25 & 3.67 & 3.70 & 28.02\% & 0.945 / 0.800 \\
 & 512 ms & 1.29 & 0.57 & -- & 3.08 & 3.49 & 2.90 & 32.81\% & 0.939 / 0.788 \\
 & 256 ms & 1.17 & 0.47 & -- & 2.78 & 3.23 & 2.06 & 39.87\% & 0.930 / 0.765 \\
 & 128 ms & 1.10 & 0.32 & -- & 2.24 & 2.95 & 1.44 & 52.29\% & 0.913 / 0.726 \\
 & 64 ms & 1.08 & 0.18 & -- & 1.82 & 2.77 & 1.22 & 67.59\% & 0.890 / 0.702 \\
\hline
\multicolumn{10}{@{}c@{}}{\setlength{\fboxsep}{0pt}\makebox[0pt][c]{\colorbox[gray]{0.92}{\makebox[\textwidth][c]{\rule[-0.45ex]{0pt}{2.9ex}\textbf{Generative (Flow Matching / Diffusion)}}}}} \\[1pt]
\textbf{SoloSpeech} & Offline & 1.92 & 0.76 & 10.19 & 3.23 & 3.76 & \textbf{4.34} & 12.38\% & 0.956 / 0.863 \\
\noalign{\vskip 1pt{\color[gray]{0.55}\hrule height 0.3pt}\vskip 1pt}
\textbf{MeanFlowTSE} & Offline & \textbf{2.21} & \textbf{0.82} & \textbf{12.68} & 3.15 & 3.55 & 4.07 & \textbf{6.75\%} & \textbf{0.966} / \textbf{0.871} \\
 & 1024 ms & 1.94 & 0.78 & 7.81 & 3.10 & 3.49 & 3.79 & 9.91\% & 0.963 / 0.865 \\
 & 512 ms & 1.74 & 0.76 & 5.84 & 2.86 & 3.33 & 3.19 & 11.32\% & 0.960 / 0.861 \\
 & 256 ms & 1.60 & 0.74 & 4.99 & 2.79 & 3.27 & 2.98 & 12.81\% & 0.958 / 0.857 \\
 & 128 ms & 1.53 & 0.72 & 4.65 & 2.73 & 3.21 & 2.78 & 13.65\% & 0.956 / 0.854 \\
 & 64 ms & 1.48 & 0.71 & 4.46 & 2.66 & 3.15 & 2.55 & 14.51\% & 0.953 / 0.850 \\
\noalign{\vskip 1pt{\color[gray]{0.55}\hrule height 0.3pt}\vskip 1pt}
\textbf{StreamFlowTSE} & 1024 ms & \textbf{2.40} & \textbf{0.83} & \textbf{13.23} & \textbf{3.31} & \textbf{3.77} & \textbf{4.29} & \textbf{8.58\%} & \textbf{0.974} / \textbf{0.896} \\
 & 512 ms & \textbf{2.32} & \textbf{0.83} & \textbf{12.90} & \textbf{3.30} & \textbf{3.75} & \textbf{4.22} & \textbf{8.61\%} & \textbf{0.972} / \textbf{0.892} \\
 & 256 ms & \textbf{2.16} & \textbf{0.81} & \textbf{12.34} & \textbf{3.27} & \textbf{3.86} & \textbf{3.91} & \textbf{9.65\%} & \textbf{0.968} / \textbf{0.882} \\
 & 128 ms & \textbf{2.04} & \textbf{0.79} & \textbf{11.43} & \textbf{3.20} & \textbf{3.61} & \textbf{3.68} & \textbf{11.49\%} & \textbf{0.964} / \textbf{0.876} \\
 & 64 ms$^{\ddagger}$ & \textbf{1.92} & \textbf{0.76} & \textbf{11.07} & \textbf{3.13} & \textbf{3.62} & \textbf{3.31} & \textbf{11.58\%} & \textbf{0.960} / \textbf{0.867} \\
\hline
\end{tabular*}
\end{table*}

%% file: sections/06_results.tex
\subsection{Results}
\label{sec:results}

\subsubsection{Libri2Mix Noisy}
Table~\ref{tab:main_noisy_results} summarizes noisy Libri2Mix performance across chunk sizes from 64 to 1,024~ms. Against streaming baselines, StreamFlowTSE outperforms streaming LauraTSE and MeanFlowTSE on every metric at every matched chunk size: at 512~ms it reaches 12.90~dB SI-SDR and 8.61\% WER, gaining 7.06~dB SI-SDR and 2.71 percentage points in WER over 512-ms MeanFlowTSE while cutting WER nearly fourfold relative to streaming LauraTSE. It also degrades far more gracefully at short latencies: even at 64~ms with two Euler steps, it maintains 11.07~dB SI-SDR and 11.58\% WER, outperforming 256-ms MeanFlowTSE on every metric, surpassing 512-ms MeanFlowTSE by over 5~dB in SI-SDR with higher perceptual quality, and exceeding 32-ms causal WeSep by nearly 2~dB in SI-SDR alongside clear gains in PESQ, ESTOI, DNSMOS, and speaker similarity.

Relative to offline systems, 512-ms StreamFlowTSE already surpasses offline WeSep and MeanFlowTSE in SI-SDR, perceptual quality, and speaker similarity, and extending the chunk to 1,024~ms leads every offline baseline in PESQ, ESTOI, SI-SDR, and speaker similarity. Offline WeSep and MeanFlowTSE retain lower WER by exploiting full-utterance future context, whereas offline codec language models achieve high non-intrusive MOS at the cost of substantially higher WER and lower intelligibility.
\input{tables/main_clean_results}

\subsubsection{Libri2Mix Clean}
Table~\ref{tab:main_clean_results} shows a consistent advantage in fidelity, perceptual quality, and recognition on clean Libri2Mix from 64 to 1,024~ms. Across all five chunk sizes, StreamFlowTSE leads streaming MeanFlowTSE by 4.16--4.86~dB in SI-SDR alongside higher PESQ, DNSMOS, P.808~MOS, NISQA, and lower WER (e.g., +4.75~dB SI-SDR and $-0.65$ percentage points in WER at 512~ms), while 3-s sliding-window MeanFlowTSE achieves slightly higher clean WeSpeaker similarity (and WavLM similarity at 64 and 128~ms) by re-processing a 3-s clean mixture window at each hop. At 1,024~ms, StreamFlowTSE surpasses offline MeanFlowTSE in PESQ and nearly matches its offline SI-SDR. Even at 64~ms with two Euler steps, StreamFlowTSE maintains 15.76~dB SI-SDR and 4.92\% WER, beating matched 64-ms MeanFlowTSE by 4.48~dB SI-SDR and exceeding causal WeSep in SI-SDR, PESQ, ESTOI, DNSMOS, and speaker similarity. Comparing the two conditions, StreamFlowTSE is also far more robust to noise than codec language models: from clean to noisy mixtures, its 512-ms WER rises by 4.7 percentage points, versus 15.8--29.0 points for the offline codec language models and 21.4 points for 512-ms LauraTSE.
\input{tables/vctk2mix_results}

\subsubsection{VCTK2Mix Out-of-Domain Generalization}
Table~\ref{tab:vctk2mix_results} evaluates zero-shot generalization to unseen VCTK speakers and DEMAND/CHiME-3 noise. StreamFlowTSE outperforms all streaming baselines on every metric at both 512 and 1,024~ms, surpassing 512-ms MeanFlowTSE by 8.39~dB SI-SDR and 10.55 percentage points in WER as well as beating causal WeSep across the board. Across all evaluated systems, 1,024-ms StreamFlowTSE achieves the highest PESQ, ESTOI, and speaker similarity overall, and outperforms offline MeanFlowTSE on every metric including WER. Offline WeSep retains the lowest WER and highest SI-SDR via full-utterance context, while offline codec language models again trade markedly higher WER for strong non-intrusive MOS. For LauraTSE, Table~\ref{tab:vctk2mix_results} reports the authors' released checkpoint because the noisy-retrained checkpoint suffers frequent empty outputs under unseen DEMAND noise, as detailed in the supplementary material.

\subsubsection{Duration Consistency}
Table~\ref{tab:output_duration} compares output-duration consistency across clean and noisy Libri2Mix in terms of exact length match rate (\textbf{Exact}) and mean absolute duration error (\textbf{MAE}). Because StreamFlowTSE, MeanFlowTSE, and WeSep reconstruct speech directly on the input STFT grid (and UniSE crops padded outputs to the mixture length), they match the input length exactly with 100.0\% match and 0.0~ms MAE. By contrast, token- and latent-decoding models introduce noticeable duration drift: LLaSE-G1, Metis-TSE, and SoloSpeech average 7.5--12.8~ms MAE offline, while autoregressive LauraTSE degrades from 28.7~ms offline to 108.8~ms at 512~ms because token-level stopping does not align with the input waveform length.

\subsubsection{Speaker Confusion Rate}
Table~\ref{tab:speaker_confusion} reports speaker confusion rate (SCR) on clean and noisy Libri2Mix, measuring how often the output more closely resembles the interferer than the target. Adapting Meng et al.~\cite{meng2026speakerconsistent}, we define SCR as the percentage of trials where the \mbox{WavLM-Base+-SV} embedding of the output has higher cosine similarity to the clean interferer than to the clean target (excluding the few empty or ultra-short LauraTSE outputs that cannot be encoded by \mbox{WavLM-Base+-SV}, $\le 23$ of 6,000 trials).

Across both conditions, 512-ms StreamFlowTSE achieves the lowest SCR among all streaming systems, at 1.00\% on clean mixtures and 1.18\% on noisy mixtures. On noisy mixtures, it cuts speaker confusions by more than half relative to 512-ms MeanFlowTSE and causal WeSep and nearly threefold relative to 512-ms LauraTSE, outperforming every offline baseline as well. On clean mixtures, it likewise leads all streaming baselines and essentially matches offline MeanFlowTSE.

\begin{table}[!t]
\centering
\caption{Output-duration consistency averaged over clean and noisy Libri2Mix (\textbf{D}: discriminative; \textbf{G}: generative).}
\label{tab:output_duration}
\footnotesize
\setlength{\tabcolsep}{3pt}
\begin{tabular*}{\columnwidth}{@{\extracolsep{\fill}}lcccc@{}}
\hline
System & Type & Chunk & Exact $\uparrow$ & MAE $\downarrow$ \\
\hline
WeSep & D & Offline/Causal & 100.0\% & 0.0~ms \\
\hline
UniSE & G & Offline & 100.0\% & 0.0~ms \\
LLaSE-G1 & G & Offline & 0.0\% & 12.8~ms \\
Metis-TSE & G & Offline & 0.0\% & 12.8~ms \\
LauraTSE & G & Offline & 13.5\% & 28.7~ms \\
 & & 512 ms & 10.9\% & 108.8~ms \\
SoloSpeech & G & Offline & 6.5\% & 7.5~ms \\
MeanFlowTSE & G & All & 100.0\% & 0.0~ms \\
StreamFlowTSE & G & All & 100.0\% & 0.0~ms \\
\hline
\end{tabular*}
\end{table}

\begin{figure}[!t]
\centering
\includegraphics[width=\columnwidth]{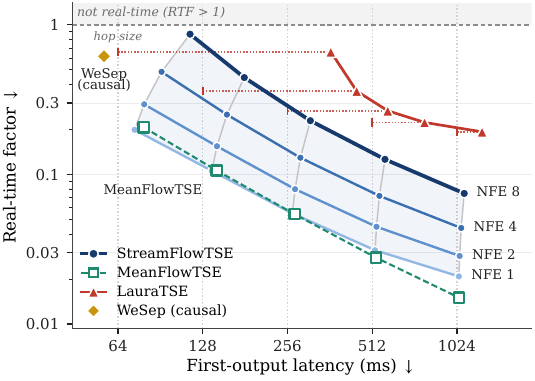}
\caption{Streaming efficiency (batch size 1, RTX~5090) on noisy Libri2Mix across chunk sizes (64--1,024~ms; 32~ms for causal WeSep). Dotted horizontal lines on LauraTSE show the gap between hop size and actual first-output latency.}
\label{fig:streaming_efficiency}
\end{figure}

\subsubsection{Streaming Efficiency}
Fig.~\ref{fig:streaming_efficiency} compares streaming efficiency (batch size 1) across chunk sizes from 64 to 1,024~ms on 50 noisy Libri2Mix test mixtures on a single RTX~5090 GPU. Real-time factor (RTF) is total compute time divided by input duration, and first-output latency measures elapsed time from mixture arrival to the first output sample.

Every evaluated configuration runs faster than real time. At 512~ms with eight Euler steps, StreamFlowTSE achieves 0.126 RTF and 567.9~ms first-output latency, cutting RTF by 43.3\% and emitting audio 217.0~ms earlier than 512-ms LauraTSE while running 4.9$\times$ faster in RTF than 32-ms causal WeSep. As detailed in the supplementary material, it does not rely on eight-step compute: without retraining, a single Euler step cuts RTF fourfold to 0.031 (close to single-step 512-ms MeanFlowTSE) while still achieving higher SI-SDR (12.70~dB) and lower WER (7.29\%) than all 512-ms streaming baselines. Across step counts, fewer steps favor recognition while more steps improve non-intrusive perceptual quality, allowing this trade-off to be tuned at deployment without retraining. At 64~ms, it remains 2.1$\times$ faster in RTF than 32-ms causal WeSep at two steps and reaches 0.199 RTF and 73.3~ms first-output latency with a single Euler step, slightly outperforming 64-ms MeanFlowTSE in both metrics. Parameter and complexity profiles are also provided in the supplementary material: at 403.0~M parameters, StreamFlowTSE matches the scale of MeanFlowTSE and, at 512~ms, achieves lower RTF than autoregressive LauraTSE and causal WeSep despite higher GMAC/s.

\input{tables/speaker_confusion}

%% file: tables/main_clean_results.tex
\begin{table*}[!t]
\centering
\caption{Target speaker extraction on clean Libri2Mix ($^{\ddagger}$uses two Euler steps).}
\label{tab:main_clean_results}
\footnotesize
\renewcommand{\arraystretch}{0.98}
\setlength{\tabcolsep}{3pt}
\begin{tabular*}{\textwidth}{@{\extracolsep{\fill}}lccccccccc@{}}
\hline
System & Chunk & PESQ $\uparrow$ & ESTOI $\uparrow$ & SI-SDR $\uparrow$ & DNSMOS $\uparrow$ & \begin{tabular}[c]{@{}c@{}}P.808\\MOS $\uparrow$\end{tabular} & NISQA $\uparrow$ & WER $\downarrow$ & \begin{tabular}[c]{@{}c@{}}WavLM / WeSpk\\SIM $\uparrow$\end{tabular} \\
\hline
\multicolumn{10}{@{}c@{}}{\setlength{\fboxsep}{0pt}\makebox[0pt][c]{\colorbox[gray]{0.92}{\makebox[\textwidth][c]{\rule[-0.45ex]{0pt}{2.9ex}\textbf{Discriminative}}}}} \\[1pt]
\textbf{WeSep} & Offline & 3.03 & 0.90 & 17.40 & 3.15 & 3.74 & 4.04 & \textbf{3.22\%} & 0.982 / 0.949 \\
 & Causal & 2.52 & 0.86 & 14.25 & 3.01 & 3.61 & 3.81 & 4.39\% & 0.978 / 0.940 \\
\hline
\multicolumn{10}{@{}c@{}}{\setlength{\fboxsep}{0pt}\makebox[0pt][c]{\colorbox[gray]{0.92}{\makebox[\textwidth][c]{\rule[-0.45ex]{0pt}{2.9ex}\textbf{Generative (LM-based)}}}}} \\[1pt]
\textbf{UniSE} & Offline & 1.66 & 0.73 & -- & \textbf{3.33} & 3.77 & 4.00 & 17.49\% & 0.947 / 0.779 \\
\noalign{\vskip 1pt{\color[gray]{0.55}\hrule height 0.3pt}\vskip 1pt}
\textbf{LLaSE-G1} & Offline & 1.29 & 0.55 & -- & 3.22 & 3.66 & 3.89 & 31.85\% & 0.918 / 0.727 \\
\noalign{\vskip 1pt{\color[gray]{0.55}\hrule height 0.3pt}\vskip 1pt}
\textbf{Metis-TSE} & Offline & 1.26 & 0.67 & -- & 3.28 & 3.70 & 4.37 & 8.97\% & 0.956 / 0.811 \\
\noalign{\vskip 1pt{\color[gray]{0.55}\hrule height 0.3pt}\vskip 1pt}
\textbf{LauraTSE} & Offline & 2.45 & 0.84 & -- & \textbf{3.33} & 3.79 & 4.30 & 4.79\% & 0.974 / 0.876 \\
 & 1024 ms & 1.80 & 0.76 & -- & 3.24 & 3.68 & 3.82 & 9.19\% & 0.965 / 0.858 \\
 & 512 ms & 1.52 & 0.69 & -- & 3.09 & 3.52 & 3.11 & 11.37\% & 0.961 / 0.846 \\
 & 256 ms & 1.29 & 0.58 & -- & 2.83 & 3.30 & 2.26 & 15.13\% & 0.953 / 0.822 \\
 & 128 ms & 1.16 & 0.45 & -- & 2.36 & 3.05 & 1.61 & 22.42\% & 0.940 / 0.782 \\
 & 64 ms & 1.11 & 0.30 & -- & 1.99 & 2.85 & 1.34 & 38.74\% & 0.915 / 0.758 \\
\hline
\multicolumn{10}{@{}c@{}}{\setlength{\fboxsep}{0pt}\makebox[0pt][c]{\colorbox[gray]{0.92}{\makebox[\textwidth][c]{\rule[-0.45ex]{0pt}{2.9ex}\textbf{Generative (Flow Matching / Diffusion)}}}}} \\[1pt]
\textbf{SoloSpeech} & Offline & 2.69 & 0.87 & 14.52 & 3.29 & \textbf{3.85} & \textbf{4.41} & 6.86\% & 0.975 / 0.932 \\
\noalign{\vskip 1pt{\color[gray]{0.55}\hrule height 0.3pt}\vskip 1pt}
\textbf{MeanFlowTSE} & Offline & \textbf{3.22} & \textbf{0.92} & \textbf{18.64} & 3.20 & 3.68 & 3.88 & 3.24\% & \textbf{0.987} / \textbf{0.960} \\
 & 1024 ms & 3.15 & 0.91 & 14.39 & 3.20 & 3.67 & 3.85 & 4.14\% & 0.986 / \textbf{0.958} \\
 & 512 ms & 3.03 & 0.91 & 13.20 & 3.19 & 3.66 & 3.80 & 4.60\% & 0.985 / \textbf{0.957} \\
 & 256 ms & 2.92 & 0.90 & 12.46 & 3.16 & 3.64 & 3.72 & 4.78\% & \textbf{0.985} / \textbf{0.956} \\
 & 128 ms & 2.80 & \textbf{0.90} & 11.78 & 3.13 & 3.62 & 3.61 & 5.00\% & \textbf{0.984} / \textbf{0.954} \\
 & 64 ms & 2.64 & \textbf{0.89} & 11.28 & 3.09 & 3.58 & 3.44 & 5.09\% & \textbf{0.983} / \textbf{0.953} \\
\noalign{\vskip 1pt{\color[gray]{0.55}\hrule height 0.3pt}\vskip 1pt}
\textbf{StreamFlowTSE} & 1024 ms & \textbf{3.36} & \textbf{0.92} & \textbf{18.55} & \textbf{3.28} & \textbf{3.75} & \textbf{4.11} & \textbf{3.77\%} & \textbf{0.987} / 0.957 \\
 & 512 ms & \textbf{3.27} & \textbf{0.92} & \textbf{17.95} & \textbf{3.27} & \textbf{3.73} & \textbf{4.07} & \textbf{3.95\%} & \textbf{0.986} / 0.955 \\
 & 256 ms & \textbf{3.15} & \textbf{0.91} & \textbf{17.32} & \textbf{3.26} & \textbf{3.72} & \textbf{4.02} & \textbf{3.97\%} & \textbf{0.985} / 0.952 \\
 & 128 ms & \textbf{2.98} & \textbf{0.90} & \textbf{16.33} & \textbf{3.23} & \textbf{3.67} & \textbf{3.86} & \textbf{4.67\%} & 0.983 / 0.949 \\
 & 64 ms$^{\ddagger}$ & \textbf{2.83} & \textbf{0.89} & \textbf{15.76} & \textbf{3.20} & \textbf{3.64} & \textbf{3.70} & \textbf{4.92\%} & 0.981 / 0.947 \\
\hline
\end{tabular*}
\end{table*}

%% file: tables/vctk2mix_results.tex
\begin{table*}[!t]
\centering
\caption{Out-of-domain target speaker extraction on VCTK2Mix ($^{\dagger}$released checkpoint).}
\label{tab:vctk2mix_results}
\footnotesize
\renewcommand{\arraystretch}{0.98}
\setlength{\tabcolsep}{3pt}
\begin{tabular*}{\textwidth}{@{\extracolsep{\fill}}lccccccccc@{}}
\hline
System & Chunk & PESQ $\uparrow$ & ESTOI $\uparrow$ & SI-SDR $\uparrow$ & DNSMOS $\uparrow$ & \begin{tabular}[c]{@{}c@{}}P.808\\MOS $\uparrow$\end{tabular} & NISQA $\uparrow$ & WER $\downarrow$ & \begin{tabular}[c]{@{}c@{}}WavLM / WeSpk\\SIM $\uparrow$\end{tabular} \\
\hline
\multicolumn{10}{@{}c@{}}{\setlength{\fboxsep}{0pt}\makebox[0pt][c]{\colorbox[gray]{0.92}{\makebox[\textwidth][c]{\rule[-0.45ex]{0pt}{2.9ex}\textbf{Discriminative}}}}} \\[1pt]
\textbf{WeSep} & Offline & \textbf{1.97} & \textbf{0.61} & \textbf{11.54} & 2.95 & 3.43 & 3.77 & \textbf{9.06\%} & \textbf{0.932} / \textbf{0.854} \\
 & Causal & 1.64 & 0.54 & 8.30 & 2.66 & 3.21 & 3.30 & 14.88\% & 0.914 / 0.817 \\
\hline
\multicolumn{10}{@{}c@{}}{\setlength{\fboxsep}{0pt}\makebox[0pt][c]{\colorbox[gray]{0.92}{\makebox[\textwidth][c]{\rule[-0.45ex]{0pt}{2.9ex}\textbf{Generative (LM-based)}}}}} \\[1pt]
\textbf{UniSE} & Offline & 1.50 & 0.47 & -- & \textbf{3.23} & \textbf{3.61} & 4.13 & 45.05\% & 0.874 / 0.721 \\
\noalign{\vskip 1pt{\color[gray]{0.55}\hrule height 0.3pt}\vskip 1pt}
\textbf{LLaSE-G1} & Offline & 1.27 & 0.34 & -- & 3.02 & 3.40 & 4.19 & 67.73\% & 0.815 / 0.654 \\
\noalign{\vskip 1pt{\color[gray]{0.55}\hrule height 0.3pt}\vskip 1pt}
\textbf{Metis-TSE} & Offline & 1.33 & 0.43 & -- & 3.13 & 3.44 & \textbf{4.59} & 25.83\% & 0.911 / 0.777 \\
\noalign{\vskip 1pt{\color[gray]{0.55}\hrule height 0.3pt}\vskip 1pt}
\textbf{LauraTSE}$^{\dagger}$ & Offline & 1.58 & 0.34 & -- & 2.64 & 3.06 & 3.24 & 38.07\% & 0.827 / 0.748 \\
\hline
\multicolumn{10}{@{}c@{}}{\setlength{\fboxsep}{0pt}\makebox[0pt][c]{\colorbox[gray]{0.92}{\makebox[\textwidth][c]{\rule[-0.45ex]{0pt}{2.9ex}\textbf{Generative (Flow Matching / Diffusion)}}}}} \\[1pt]
\textbf{SoloSpeech} & Offline & 1.93 & 0.58 & 8.74 & 3.05 & 3.56 & 4.25 & 18.07\% & 0.929 / 0.849 \\
\noalign{\vskip 1pt{\color[gray]{0.55}\hrule height 0.3pt}\vskip 1pt}
\textbf{MeanFlowTSE} & Offline & 1.96 & \textbf{0.61} & 10.86 & 2.94 & 3.33 & 3.82 & 12.99\% & 0.931 / \textbf{0.854} \\
 & 1024 ms & 1.55 & 0.53 & 5.32 & 2.69 & 3.16 & 2.95 & 20.12\% & 0.908 / 0.831 \\
 & 512 ms & 1.43 & 0.49 & 2.81 & 2.54 & 2.98 & 2.42 & 24.28\% & 0.897 / 0.816 \\
\noalign{\vskip 1pt{\color[gray]{0.55}\hrule height 0.3pt}\vskip 1pt}
\textbf{StreamFlowTSE} & 1024 ms & \textbf{2.14} & \textbf{0.63} & \textbf{11.44} & \textbf{3.16} & \textbf{3.56} & \textbf{4.47} & \textbf{12.43\%} & \textbf{0.948} / \textbf{0.880} \\
 & 512 ms & \textbf{2.07} & \textbf{0.62} & \textbf{11.20} & \textbf{3.14} & \textbf{3.52} & \textbf{4.32} & \textbf{13.73\%} & \textbf{0.944} / \textbf{0.874} \\
\hline
\end{tabular*}
\end{table*}

%% file: tables/speaker_confusion.tex
\begin{table}[!t]
\centering
\caption{Speaker confusion rate (SCR) on clean and noisy Libri2Mix.}
\label{tab:speaker_confusion}
\footnotesize
\setlength{\tabcolsep}{3pt}
\begin{tabular*}{\columnwidth}{@{\extracolsep{\fill}}lcccc@{}}
\hline
System & Type & Chunk & Clean (\%) $\downarrow$ & Noisy (\%) $\downarrow$ \\
\hline
WeSep & D & Offline & 1.02 & 1.60 \\
 & & Causal & 1.20 & 2.72 \\
\hline
UniSE & G & Offline & 5.12 & 7.78 \\
LLaSE-G1 & G & Offline & 8.62 & 12.53 \\
Metis-TSE & G & Offline & 1.57 & 2.38 \\
LauraTSE & G & Offline & \textbf{0.70} & 1.96 \\
 & & 512 ms & 1.57 & 3.36 \\
SoloSpeech & G & Offline & 4.13 & 4.80 \\
MeanFlowTSE & G & Offline & 0.98 & \textbf{1.30} \\
 & & 512 ms & 1.08 & 2.40 \\
StreamFlowTSE & G & 512 ms & \textbf{1.00} & \textbf{1.18} \\
\hline
\end{tabular*}
\end{table}

%% file: sections/ablation_studies.tex
\begin{figure}[!t]
\centering
\includegraphics[width=0.96\columnwidth]{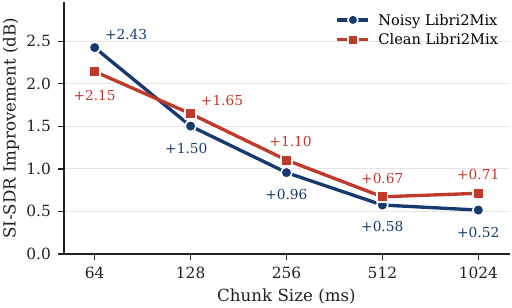}
\caption{Stage~2 SI-SDR improvement over Stage~1 on the Libri2Mix test set (matched $\mathrm{NFE}=8$ at 128--1,024~ms; matched $\mathrm{NFE}=2$ at 64~ms).}
\label{fig:stage2_chunk_gain}
\end{figure}

\subsection{Ablation Study}
\label{sec:ablations}
To isolate each training stage, auxiliary objective, and conditioning component, we conduct two ablation suites on noisy Libri2Mix at 512~ms using eight Euler steps.

\setcounter{dbltopnumber}{3}
\subsubsection{Stage 2 Training and Auxiliary Losses}
\label{sec:ablation_stage2}
\input{tables/ablation_stage2}
Table~\ref{tab:ablation_stage2} evaluates Stage~2 fine-tuning from the same converged 2,000-epoch Stage~1 checkpoint. Predicted-history rollout fine-tuning alone improves nearly every metric over Stage~1, raising SI-SDR by 0.24~dB and lowering WER by 0.58 percentage points by mitigating train--inference exposure bias. Adding the five waveform-level auxiliary losses yields further gains in waveform fidelity and perceptual quality, including +0.33~dB SI-SDR, +0.12 PESQ, and +0.23 NISQA at comparable WER. Leave-one-out ablations in the supplementary material confirm that each term acts primarily along its intended axis (SI-SDR broadly, HuBERT on PESQ, speaker loss on WeSpeaker SIM, and DNSMOS/P.808 on non-intrusive quality), so we retain all five.

Because Stage~2 trains the extractor directly against frozen DNSMOS~P.835, P.808~MOS, and WeSpeaker~ECAPA-TDNN losses, we verify that these gains generalize to independent metrics. Relative to both Stage~1 and rollout-only fine-tuning, auxiliary supervision consistently lifts the never-optimized NISQA predictor, intrusive PESQ and ESTOI, and speaker similarity under both independent evaluation encoders, WavLM-Base+-SV and WeSpeaker~ResNet221-LM.

As shown in Fig.~\ref{fig:stage2_chunk_gain}, the benefits of second-stage fine-tuning grow sharply as the chunk size decreases: test SI-SDR gains stay modest at +0.52 to +0.71~dB at 512--1,024~ms, but reach +2.15~dB (clean) and +2.43~dB (noisy) at 64~ms. Shorter chunks expose less current speech and feed model predictions back into the 1.024-s history far more frequently (16 chunks at 64~ms versus 2 at 512~ms), amplifying error accumulation beyond what Stage~1 synthetic corruption covers. Fine-tuning on model-predicted histories together with the five auxiliary losses substantially narrows this gap.

\subsubsection{Stage 1 Conditioning and History Corruption}
\label{sec:ablation_structure}
\input{tables/ablation_correction_histories}
Table~\ref{tab:ablation_correction_histories} ablates Stage~1 conditioning and history corruption under the same 2,000-epoch setup.

\input{tables/ablation_adaptation_decomp}
\noindent\textbf{Role-aware identity adaptation.} The complete Stage~1 model achieves the best fidelity, recognition, and lowest speaker confusion rate (SCR). Removing role-aware adaptation reverts speaker FiLM to the static enrollment embedding, raising SCR to 2.00\% and degrading both SI-SDR and WER. Because static FiLM alone yields slightly higher SCR than omitting the speaker branch altogether, the SCR reduction comes specifically from chunkwise adaptation. Table~\ref{tab:ablation_adaptation_decomp} further confirms the benefit of paired histories and role-aware updates over direct MLP fusion: dropping the mixture residual $r$---either at inference or during retraining---raises SCR to 1.67\% and 1.83\%, while replacing role-aware adaptation with direct MLP fusion over both streams degrades all three metrics, leaving SCR at 1.93\%. In a diagnostic probe reported in the supplementary material, replacing the extracted-speech history $y$ with interfering speech causes the role head to classify $y$ as interferer, raise the target probability of $r$, and preserve higher post-swap SI-SDR than static FiLM during recovery.

\noindent\textbf{Bounded histories and corruption.} In Table~\ref{tab:ablation_correction_histories}, removing the extracted-speech spectral history ($\mathbf H_k^s$) fed to the flow backbone (while retaining waveform histories for identity adaptation) causes the larger NISQA drop, whereas removing the mixture spectral history ($\mathbf H_k^x$) more strongly degrades PESQ, SI-SDR, and WER. Disabling synthetic history corruption severely degrades predicted-history performance, raising SCR by nearly 2.5$\times$. Removing both histories and adaptation lowers SI-SDR to 10.90~dB, showing that bounded dual histories, synthetic corruption, role-aware adaptation, and Stage~2 fine-tuning together add +2.00~dB SI-SDR, reduce WER by 3.8 percentage points, and cut SCR by more than half over the history-free backbone.

\input{tables/ablation_direct_regression}
\noindent\textbf{Rectified flow vs.\ direct regression.} Table~\ref{tab:ablation_direct_reg} compares Stage~1 rectified flow against a matched direct spectral regression variant ($t \equiv 0$) trained with the identical architecture, conditioning, adaptive MSE loss, and 2,000-epoch budget to predict the clean spectrum in one pass. Even at matched single-step inference, Stage~1 rectified flow outperforms direct regression by +0.75~dB SI-SDR, +0.08 PESQ, and $-1.10$ percentage points in WER, while eight-step flow surpasses it on every reported metric. Integrating the flow over more steps further refines the output of the same network: from one to eight Euler steps, DNSMOS rises from 3.12 to 3.25, NISQA from 3.81 to 3.98, and WeSpeaker SIM from 0.863 to 0.884, mirroring the full-model step-count trend in Section~\ref{sec:results}. Because a one-pass regressor has no such refinement path, these additional perceptual gains arise directly from continuous flow transport.

%% file: tables/ablation_stage2.tex
\begin{table*}[!t]
\centering
\caption{Stage~2 predicted-history rollout and auxiliary-loss ablation on noisy Libri2Mix at 512~ms.}
\label{tab:ablation_stage2}
\footnotesize
\renewcommand{\arraystretch}{1.0}
\setlength{\tabcolsep}{3pt}
\begin{tabular*}{\textwidth}{@{\extracolsep{\fill}}lcccccccc@{}}
\hline
\multicolumn{1}{@{\extracolsep{\fill}}c}{Variant} & PESQ $\uparrow$ & ESTOI $\uparrow$
& SI-SDR $\uparrow$ & DNSMOS $\uparrow$
& \begin{tabular}[c]{@{}c@{}}P.808\\MOS $\uparrow$\end{tabular} & NISQA $\uparrow$ & WER $\downarrow$
& \begin{tabular}[c]{@{}c@{}}WavLM / WeSpk\\SIM $\uparrow$\end{tabular} \\
\hline
StreamFlowTSE & \textbf{2.32} & \textbf{0.83} & \textbf{12.90} & \textbf{3.30} & \textbf{3.75} & \textbf{4.22} & 8.61\% & \textbf{0.972} / \textbf{0.892} \\
Without auxiliary losses & 2.20 & 0.82 & 12.57 & 3.27 & 3.64 & 3.99 & \textbf{8.49\%} & 0.969 / 0.887 \\
Without Stage~2 (Stage~1) & 2.16 & 0.82 & 12.33 & 3.25 & 3.63 & 3.98 & 9.07\% & 0.968 / 0.884 \\
\hline
\end{tabular*}
\end{table*}

%% file: tables/ablation_correction_histories.tex
\begin{table*}[!t]
\centering
\caption{Stage~1 identity-conditioning, spectral-history, and history-corruption ablations on noisy Libri2Mix at 512~ms ($\checkmark$: included; $\times$: removed).}
\label{tab:ablation_correction_histories}
\footnotesize
\renewcommand{\arraystretch}{1.0}
\setlength{\tabcolsep}{1.2pt}
\begin{tabular*}{\textwidth}{@{\extracolsep{\fill}}*{14}{c}@{}}
\hline
\begin{tabular}[c]{@{}c@{}}Speaker\\FiLM\end{tabular}
& \begin{tabular}[c]{@{}c@{}}Role-aware\\adaptation\end{tabular}
& \begin{tabular}[c]{@{}c@{}}Extracted-speech\\history ($\mathbf H_k^s$)\end{tabular}
& \begin{tabular}[c]{@{}c@{}}Mixture\\history ($\mathbf H_k^x$)\end{tabular}
& \begin{tabular}[c]{@{}c@{}}History\\corruption\end{tabular}
& PESQ $\uparrow$ & ESTOI $\uparrow$
& SI-SDR $\uparrow$ & DNSMOS $\uparrow$
& \begin{tabular}[c]{@{}c@{}}P.808\\MOS $\uparrow$\end{tabular}
& NISQA $\uparrow$ & WER $\downarrow$
& \begin{tabular}[c]{@{}c@{}}WavLM / WeSpk\\SIM $\uparrow$\end{tabular}
& \begin{tabular}[c]{@{}c@{}}SCR\\(\%) $\downarrow$\end{tabular} \\
\hline
$\checkmark$ & $\checkmark$ & $\checkmark$ & $\checkmark$ & $\checkmark$ & \textbf{2.16} & \textbf{0.82} & \textbf{12.33} & \textbf{3.25} & 3.63 & 3.98 & \textbf{9.07\%} & \textbf{0.968} / \textbf{0.884} & \textbf{1.35} \\
\noalign{\vskip 1pt{\color[gray]{0.55}\hrule height 0.3pt}\vskip 1pt}
$\checkmark$ & $\times$ & $\checkmark$ & $\checkmark$ & $\checkmark$ & 2.15 & 0.81 & 12.06 & \textbf{3.25} & 3.63 & 3.96 & 9.86\% & 0.966 / 0.882 & 2.00 \\
$\times$ & $\times$ & $\checkmark$ & $\checkmark$ & $\checkmark$ & 2.10 & 0.81 & 12.10 & 3.24 & 3.62 & 3.97 & 9.36\% & 0.964 / 0.877 & 1.90 \\
\noalign{\vskip 1pt{\color[gray]{0.55}\hrule height 0.3pt}\vskip 1pt}
$\checkmark$ & $\checkmark$ & $\times$ & $\checkmark$ & $\checkmark$ & 2.11 & 0.81 & 12.05 & \textbf{3.25} & 3.62 & 3.92 & 9.83\% & 0.966 / 0.879 & 1.58 \\
$\checkmark$ & $\checkmark$ & $\checkmark$ & $\times$ & $\checkmark$ & 2.08 & 0.80 & 11.82 & \textbf{3.25} & 3.63 & 3.97 & 10.79\% & 0.965 / 0.877 & 1.90 \\
$\checkmark$ & $\checkmark$ & $\checkmark$ & $\checkmark$ & $\times$ & 2.12 & 0.80 & 11.68 & 3.24 & \textbf{3.64} & \textbf{4.04} & 11.16\% & 0.964 / 0.878 & 3.33 \\
\noalign{\vskip 1pt{\color[gray]{0.55}\hrule height 0.3pt}\vskip 1pt}
$\checkmark$ & $\times$ & $\times$ & $\times$ & $\times$ & 1.97 & 0.78 & 10.90 & 3.23 & 3.59 & 3.84 & 12.43\% & 0.961 / 0.871 & 2.68 \\
\hline
\end{tabular*}
\end{table*}

%% file: tables/ablation_adaptation_decomp.tex
\begin{table}[!t]
\centering
\caption{Role-aware adaptation decomposition for 512-ms Stage~1 models on noisy Libri2Mix.}
\label{tab:ablation_adaptation_decomp}
\footnotesize
\renewcommand{\arraystretch}{1.0}
\setlength{\tabcolsep}{4pt}
\begin{tabular*}{\columnwidth}{@{\extracolsep{\fill}}lccc@{}}
\hline
Variant & SI-SDR $\uparrow$ & WER $\downarrow$ & SCR\ (\%) $\downarrow$ \\
\hline
\multicolumn{4}{c}{\textbf{Inference-time ablation (same Stage~1 weights)}} \\
Full adaptation ($y, r$) & \textbf{12.33} & \textbf{9.07\%} & \textbf{1.35} \\
Mask residual $r$ ($y$ only) & 12.24 & 9.36\% & 1.67 \\
Disable adaptation (static FiLM) & 12.17 & 9.53\% & 1.87 \\
\hline
\multicolumn{4}{c}{\textbf{Retrained Stage~1 variants}} \\
Retrained without residual $r$ & 12.23 & 9.50\% & 1.83 \\
Retrained MLP fusion ($y, r$) & 12.28 & 9.68\% & 1.93 \\
Retrained without adaptation & 12.06 & 9.86\% & 2.00 \\
\hline
\end{tabular*}
\end{table}

%% file: tables/ablation_direct_regression.tex
\begin{table*}[!t]
\centering
\caption{Controlled Stage~1 objective comparison on noisy Libri2Mix at 512~ms: direct spectral regression ($t \equiv 0$) versus rectified flow on the identical architecture.}
\label{tab:ablation_direct_reg}
\footnotesize
\renewcommand{\arraystretch}{1.0}
\setlength{\tabcolsep}{2.2pt}
\begin{tabular*}{\textwidth}{@{\extracolsep{\fill}}lccccccccc@{}}
\hline
Variant (512 ms Stage~1) & NFE & PESQ $\uparrow$ & ESTOI $\uparrow$ & SI-SDR $\uparrow$ & DNSMOS $\uparrow$ & \begin{tabular}[c]{@{}c@{}}P.808\\MOS $\uparrow$\end{tabular} & NISQA $\uparrow$ & WER $\downarrow$ & \begin{tabular}[c]{@{}c@{}}WavLM / WeSpk\\SIM $\uparrow$\end{tabular} \\
\hline
Direct spectral regression & 1 & 2.04 & 0.79 & 11.64 & 3.18 & 3.53 & 3.85 & 9.27\% & 0.961 / 0.852 \\
Rectified flow & 1 & 2.12 & 0.80 & \textbf{12.39} & 3.12 & 3.51 & 3.81 & \textbf{8.17\%} & 0.963 / 0.863 \\
Rectified flow & 8 & \textbf{2.16} & \textbf{0.82} & 12.33 & \textbf{3.25} & \textbf{3.63} & \textbf{3.98} & 9.07\% & \textbf{0.968} / \textbf{0.884} \\
\hline
\end{tabular*}
\end{table*}

%% file: sections/07_conclusion.tex
\section{Conclusion}
\label{sec:conclusion}

We have presented \textbf{StreamFlowTSE}, a flow-based streaming target speaker extractor that refines each buffered complex mixture chunk directly on the STFT grid and synthesizes waveforms via causal overlap-add. Bounded mixture and extracted-speech histories provide cross-boundary acoustic context, while role-aware identity adaptation pairs past emitted speech with its mixture residual to adjust speaker conditioning chunk by chunk. A two-stage training protocol couples rollout-free synthetic history corruption in Stage~1 with predicted-history rollouts and five waveform-level auxiliary losses in Stage~2.

On clean and noisy Libri2Mix across chunk sizes from 64 to 1,024~ms, as well as zero-shot out-of-domain VCTK2Mix, StreamFlowTSE consistently outperforms chunk-matched streaming baselines in fidelity, perceptual quality, and recognition while delivering strong intelligibility, high speaker consistency, low speaker confusion on Libri2Mix, and real-time inference across all evaluated chunk sizes. Controlled ablations confirm the distinct contributions of continuous rectified-flow transport, dual bounded histories with synthetic corruption, chunkwise role-aware adaptation, and Stage~2 waveform supervision.

\noindent\textbf{Limitations and future work.} To compare fairly with existing TSE baselines, we train StreamFlowTSE on Libri2Mix and evaluate it on Libri2Mix and VCTK2Mix, two standard two-talker benchmarks. Consequently, we have not yet evaluated it under real-world conditions such as real recordings, reverberation, multiple interferers, or long conversations. Future work will extend training and evaluation to these scenarios and explore lighter architectures for edge deployment.